\documentclass[a4paper,11pt]{article}
\usepackage{jheppub} 
\usepackage{lineno}
\usepackage{tikz}
\usepackage{bm}
\usepackage{mathtools}
\usepackage{braket}
\linenumbers

\title{\boldmath A Pretty Good Measurement in Quantum Cosmology}

\author{Ben Freivogel$^{*,\dagger}$, \textbf{Alessandro Fumagalli}$^{*,\dagger}$, \textbf{Michailangelos Pierratos}$^{*}$}
\affiliation{$^{\dagger}$ GRAPPA, University of Amsterdam, Science Park 904, 1090 GL Amsterdam, The Netherlands}
\affiliation{$^{*}$ ITFA, University of Amsterdam, Science Park 904, 1090 GL Amsterdam, The Netherlands}

\emailAdd{ B.W.Freivogel@uva.nl, a.fumagalli@uva.nl, m.pierratos@uva.nl}

\abstract{
We reconsider the problem of properly normalizing probabilities of the wavefunction of the universe when the inner product between states defined by field and metric configurations at the boundary is computed by the gravitational path integral. In any theory of quantum gravity that includes contributions from disconnected topologies, 
this basis of states is non-orthogonal. In this context, recent work suggested that implementing standard projective measurements makes the no-boundary proposal not predictive. 
Here, we point out that  quantum measurements of non-orthogonal states are naturally described by positive operator-valued measures (POVMs) rather than by the naive projections. A natural choice of POVM that we implement is the pretty good measurement (PGM). Under certain reasonable assumptions, we show that measuring in the no-boundary state with the PGM resolves this issue, reproducing the Hartle-Hawking result. 
}

\makeatletter
\gdef\@fpheader{}
\makeatother

\begin{document}
\nolinenumbers
\maketitle
\raggedbottom
\section{Introduction}
The gravitational path integral (GPI) is widely believed to provide an effective framework for quantum gravity \cite{PhysRevD.15.2752}, allowing us to study some of its aspects in terms of the low-energy degrees of freedom of the theory. Its main cosmological application, as proposed by
Hartle and Hawking, is in the context of the wavefunction of the universe \cite{PhysRevD.28.2960}. In this framework, the path integral is used to define a wavefunction that takes as arguments the values of the metric and fields at some codimension-one surface. This surface can be thought of as the reheating surface in an inflationary scenario. One of these degrees of freedom is usually used as a clock; we denote its boundary value by $\phi_b$ and the rest of the fields and metric by $J$. The wavefunction is then given by
\begin{align}\label{eq:HH}
    \psi(J,\phi_b)=\int^{J,\phi_b}_\emptyset \mathcal{D}g \mathcal{D}\chi e^{iS(g,\chi)}\,.
\end{align}  
The proposal of Hartle and Hawking is to integrate over (possibly) complex geometries that have no boundary other than the one where the conditions $J$ are specified, hence the name no-boundary proposal \cite{PhysRevD.28.2960,Halliwell:1989dy}. We denote the absence of a boundary by $\emptyset$ in \eqref{eq:HH} and refer to this as the no-boundary wavefunction. The standard approach to quantum cosmology is to interpret the squared modulus of this no-boundary wavefunction as a quantity that is proportional to the probability distribution for our universe to be in a certain configuration $\{J,\phi_b\}$ of metric and matter fields \cite{PhysRevD.28.2960}. In a semiclassical approximation, the simplest homogeneous saddle of this path integral is known as the Hartle-Hawking (HH) wavefunction. Its weighting of the gravitational zero modes strongly favours a very small amount of inflation \cite{Vilenkin:1987kf}; this tension and possible resolutions have been discussed extensively \cite{Vilenkin:1986cy, Hartle:2007gi, lehners2023reviewnoboundarywavefunction, maldacena2024commentsboundarywavefunctionslow, fumagalli2025sitterbraketwormholes, Ivo:2024ill,Blommaert:2025rgw, Godet:2026gqw, blommaert2026cosmologicalnecklaceproblem}. However, if we condition on the values of these homogeneous modes, the HH state predicts configurations of short-wavelength perturbations around the background that are in line with the observed CMB and large-scale structure \cite{PhysRevD.31.1777}.

This application of the GPI represents an appealing route towards quantum gravity in cosmological setups. However, it comes with its share of open problems, some of which we have already mentioned. The one that we will focus on in this paper is how to define normalized probabilities for measurements using the wavefunction \eqref{eq:HH}. This problem connects to that of understanding the gravitational Hilbert space for which the GPI provides an effective description \cite{harlow2026observersalphaparametershartlehawkingstate}, and more generally to various outstanding issues of the GPI, such as the contributions of different topologies \cite{HAWKING1987337,PhysRevD.37.904,PhysRevD.34.2267,saad2019jtgravitymatrixintegral}, the factorization problem \cite{Maldacena_2004,saad2019jtgravitymatrixintegral}, the counting of states \cite{Strominger_1996,Banihashemi_2025,deboer2026microstatecountingdefectssitter,balasubramanian2026countstatesgravity, GIBBONS1978141, horowitz2025constraints}, the imaginary factors in the sphere partition function \cite{Polchinski:1988ua,Maldacena:2024spf,Shi:2025amq,Ivo:2025yek,Chen:2025jqm,Ali:2026vrq}, the one-dimensional Hilbert space \cite{harlow2025quantummechanicsobserversgravity} and the need to include observers \cite{witten2023algebrasregionsobservers,Chandrasekaran_2023,harlow2025quantummechanicsobserversgravity,harlow2026observersalphaparametershartlehawkingstate,zhao2026itbithartlehawkingstate}. This complex web of problems has led to various interpretations of the GPI \cite{harlow2026observersalphaparametershartlehawkingstate}, which will enter our discussion below.

One approach to constructing a Hilbert space using the GPI is to think of the wavefunction \eqref{eq:HH} as an overlap between a state $\ket{J}_{\phi_b}$ defined by the set of boundary conditions $J$ at a surface determined by a particular value of the clock field $\phi_b$ and another state, determined by the no-boundary prescription, which we will denote by $\ket{\emptyset}$ and refer to as the no-boundary state. Their overlap is
\begin{align}
	\psi(J,\phi_b)=\prescript{}{\phi_b}{\braket{J|\emptyset}}.
\end{align}
In the terminology we use, the HH state is a semiclassical contribution to the no-boundary state.
The role of the clock field is to select the Cauchy surface on which the states are defined. Changing its value could generically change the states\footnote{It could also be that in some regimes the states are related by some evolution operator or a different gauge. See \cite{Cotler:2022weg} for a discussion of these issues.} and the probabilities we define, but our construction can be applied at any value of $\phi_b$, so we will suppress this label in the rest of the paper.

Notice that at this level, the wavefunction has not been normalized yet. While short-wavelength modes on a fixed background can be normalized using the usual QFT inner product, the normalization of the gravitational zero modes \cite{hawking1986operatororderingflatness,barvinsky1990normalisabilityhartlehawking, held2025hilbertspacesitterjt,CotlerJensen2024, abdalla2026consistentevaluationnoboundaryproposal}, and hence of the full states $\ket{J}$, is subtle.
One approach to this problem is to postulate, as we did for the wavefunction, that the GPI itself can be used to define an inner product between two quantum states labelled by $I,J$:
\begin{align}
	\braket{J|I}_\text{GPI}= \int_I^J  \mathcal{D}g \mathcal{D}\chi e^{iS(g,\chi)}.
\end{align}
The interpretation of the GPI as computing such overlaps has been dubbed Baby Universe Field Theory \cite{COLEMAN1988867,Marolf_2020}, and we will sometimes refer to it by the shorthand BUFT.
Importantly, if we interpret the path integral as summing over all geometries and all topologies, then in addition to the connected contributions we may also find contributions from the no-boundary state defined above
\begin{align}
	\braket{J|I}_\text{GPI}= \braket{J|I}_\text{GPI}\Big|_{\rm{conn.}}+\frac{\braket{J|\emptyset}\braket{\emptyset|I}}{\braket{\emptyset|\emptyset}}+\dots\,.
\end{align}

We will now explain how a naive normalization that uses this overlap leads to a puzzle \cite{abdalla2026consistentevaluationnoboundaryproposal} and how we resolve it in this work. In particular, the authors of \cite{abdalla2026consistentevaluationnoboundaryproposal} proposed to compute the probability of obtaining $J$ when the universe starts from the no-boundary state $\ket{\emptyset}$ as (we suppress the GPI suffix, indicating that the inner products are now computed with the prescription above)
$$P_{\emptyset}(J)=\frac{|\braket{J|\emptyset}|^2}{\braket{J|J}\braket{\emptyset|\emptyset}}=
\,.
$$
In these pictures, the cap denotes the HH state, which is a complex geometry, and the cylinder denotes a purely Lorentzian saddle point that connects the two Cauchy surfaces. One can also consider higher-genus contributions, which are generically not on-shell solutions and are suppressed in the semiclassical regime.
In this regime, the disconnected contribution (two HH states) dominates over the cylinder in the $G_{N}\rightarrow 0$ limit, so this prescription gives 
\begin{equation}
    \bm{P_{\emptyset}(J)\approx 1}
\end{equation}
for any $J$, effectively stripping the no-boundary proposal of its predictive power. This result questions the fact that the Hartle-Hawking state furnishes correlations in line with the observed ones for perturbations around the background.
Moreover, as was also noted recently in \cite{lehners2026connectedgeometriesgravitationalpath}, the overlap between two arbitrary states $\ket{I}$ and $\ket{J}$ is dominated by the disconnected contributions
$$\begin{tikzpicture}[x=0.5pt,y=0.5pt,yscale=-1,xscale=1]

\draw  [draw opacity=0][fill={rgb, 255:red, 223; green, 183; blue, 114 }  ,fill opacity=0.7 ] (384.42,56.21) .. controls (382.3,86.41) and (366.32,109.76) .. (347.14,109.45) .. controls (328.41,109.15) and (313.12,86.36) .. (310.96,57.09) -- (347.68,49.67) -- cycle ; \draw  [color={rgb, 255:red, 0; green, 0; blue, 0 }  ,draw opacity=0 ] (384.42,56.21) .. controls (382.3,86.41) and (366.32,109.76) .. (347.14,109.45) .. controls (328.41,109.15) and (313.12,86.36) .. (310.96,57.09) ;  
\draw  [color={rgb, 255:red, 223; green, 183; blue, 114 }  ,draw opacity=0.67 ][fill={rgb, 255:red, 255; green, 255; blue, 255 }  ,fill opacity=1 ] (310.67,56.53) .. controls (310.61,47.82) and (327.08,40.57) .. (347.46,40.33) .. controls (367.83,40.09) and (384.4,46.95) .. (384.45,55.65) .. controls (384.51,64.35) and (368.04,71.6) .. (347.66,71.85) .. controls (327.29,72.09) and (310.72,65.23) .. (310.67,56.53) -- cycle ;
\draw  [draw opacity=0][fill={rgb, 255:red, 223; green, 183; blue, 114 }  ,fill opacity=0.7 ] (310.93,180.73) .. controls (313,150.53) and (328.94,127.14) .. (348.11,127.42) .. controls (366.85,127.69) and (382.17,150.46) .. (384.37,179.73) -- (347.68,187.21) -- cycle ; \draw  [color={rgb, 255:red, 0; green, 0; blue, 0 }  ,draw opacity=0 ] (310.93,180.73) .. controls (313,150.53) and (328.94,127.14) .. (348.11,127.42) .. controls (366.85,127.69) and (382.17,150.46) .. (384.37,179.73) ;  
\draw  [color={rgb, 255:red, 223; green, 183; blue, 114 }  ,draw opacity=0.67 ][fill={rgb, 255:red, 255; green, 255; blue, 255 }  ,fill opacity=1 ] (310.57,180.32) .. controls (310.51,171.62) and (326.98,164.37) .. (347.36,164.12) .. controls (367.73,163.88) and (384.3,170.74) .. (384.35,179.45) .. controls (384.41,188.15) and (367.94,195.4) .. (347.56,195.64) .. controls (327.19,195.89) and (310.62,189.03) .. (310.57,180.32) -- cycle ;
\draw  [color={rgb, 255:red, 223; green, 183; blue, 114 }  ,draw opacity=1 ][fill={rgb, 255:red, 223; green, 183; blue, 114 }  ,fill opacity=0.7 ] (384.73,179.51) .. controls (384.8,188.21) and (368.34,195.5) .. (347.96,195.78) .. controls (327.59,196.06) and (311.01,189.23) .. (310.94,180.53) .. controls (310.87,171.82) and (327.33,164.53) .. (347.71,164.25) .. controls (368.09,163.97) and (384.66,170.8) .. (384.73,179.51) -- cycle ;
\draw  [color={rgb, 255:red, 223; green, 183; blue, 114 }  ,draw opacity=1 ][fill={rgb, 255:red, 223; green, 183; blue, 114 }  ,fill opacity=0.27 ] (384.45,55.51) .. controls (384.52,64.22) and (368.06,71.5) .. (347.69,71.78) .. controls (327.31,72.06) and (310.73,65.24) .. (310.66,56.53) .. controls (310.59,47.82) and (327.06,40.54) .. (347.43,40.26) .. controls (367.81,39.98) and (384.38,46.81) .. (384.45,55.51) -- cycle ;

\draw (345.17,16.46) node [anchor=north west][inner sep=0.75pt]  [font=\small,color={rgb, 255:red, 223; green, 183; blue, 114 }  ,opacity=1 ]  {$J$};
\draw (340.69,200.37) node [anchor=north west][inner sep=0.75pt]  [font=\small,color={rgb, 255:red, 223; green, 183; blue, 114 }  ,opacity=1 ]  {$I$};
\draw (220,107.4) node [anchor=north west][inner sep=0.75pt]    {$\braket{J|I} \approx $};

\end{tikzpicture}\,.
$$
This means that the overlap between different boundary conditions at the same value of the clock would be large, implying that after a state has been prepared, there is a high probability of transitioning to any other state.
This is evidently not consistent with a semiclassical observer's experience inside de Sitter. 

Finally, evidence from holography and the non-factorization problem suggests that the GPI may be implicitly implementing some form of coarse-graining or averaging \cite{Cotler_2017,saad2019jtgravitymatrixintegral,Langhoff_2020,chandra2022coarsegrainingpurestates,de_Boer_2024,liu2026rampplateauwormholesaveraging}. This gives rise to the statistical interpretation, which resembles BUFT but includes additional wormhole contributions. One of the main successes of this approach is that it reproduces unitary evaporation for black holes \cite{penington2020entanglementwedgereconstruction,almheiri2019entropybulkquantumfields,almheiri2021entropyhawkingradiation,penington2020replicawormholesblackhole, Almheiri_2020}. In this formulation, one averages products of inner products and includes in the GPI geometries that connect boundaries $I,J,\dots$ associated with different overlaps. With the normalization above, all the probabilities are one \cite{abdalla2026consistentevaluationnoboundaryproposal}, a result consistent with a possible one-dimensional fundamental Hilbert space \cite{harlow2025quantummechanicsobserversgravity}.

In this work, we argue that the origin of some of these problems could be traced back to the normalization used in \cite{abdalla2026consistentevaluationnoboundaryproposal}. We propose an alternative prescription for performing measurements in quantum cosmology, based on the non-orthogonal nature of the $\ket{J}$ basis. Drawing from standard quantum-mechanical methods for dealing with non-orthogonal states, we suggest that measurements are described by positive operator-valued measures (POVMs) \cite{Davies:1970cf}. A particular choice of POVM that we employ is the pretty good measurement (PGM) \cite{Belavkin01011975,Hausladen:1994amu}:
\begin{align}
	M_J=S^{-1/2}\ket{J}\bra{J}S^{-1/2}\,,\quad S=\sum_J \ket{J}\bra{J}\,.
\end{align}
We construct this POVM first at leading bulk topological order and apply it to two concrete examples: Jackiw-Teitelboim gravity in de Sitter \cite{Jackiw, Teitelboim, MaldacenaTuriaciYang} and a four-dimensional slow-roll inflation example \cite{abdalla2026consistentevaluationnoboundaryproposal}. The assumption that goes into this construction is that a consistent way to cut and glue geometries in the path integral amounts to fixing a certain value of the clock, which selects a Cauchy slice, and integrating over the remaining degrees of freedom\footnote{This is certainly true for late-time surfaces in the concrete examples we consider. In the generic case, this is an additional assumption, which we will motivate.}. Moreover, we restrict ourselves to universes with a single spatial component.

In these cases, when we evaluate our measurement in the no-boundary state, we obtain
\begin{equation}\label{eq:intromainHH}P_{\emptyset}(M_J)\approx ~~\begin{tikzpicture}[x=0.5pt,y=0.5pt,yscale=-1,xscale=1,baseline={([yshift=0pt]current bounding box.center)}]

\draw  [draw opacity=0][fill={rgb, 255:red, 223; green, 183; blue, 114 }  ,fill opacity=0.7 ] (384.42,56.21) .. controls (382.3,86.41) and (366.32,109.76) .. (347.14,109.45) .. controls (328.41,109.15) and (313.12,86.36) .. (310.96,57.09) -- (347.68,49.67) -- cycle ; \draw  [color={rgb, 255:red, 0; green, 0; blue, 0 }  ,draw opacity=0 ] (384.42,56.21) .. controls (382.3,86.41) and (366.32,109.76) .. (347.14,109.45) .. controls (328.41,109.15) and (313.12,86.36) .. (310.96,57.09) ;  
\draw  [color={rgb, 255:red, 223; green, 183; blue, 114 }  ,draw opacity=0.67 ][fill={rgb, 255:red, 255; green, 255; blue, 255 }  ,fill opacity=1 ] (310.67,56.53) .. controls (310.61,47.82) and (327.08,40.57) .. (347.46,40.33) .. controls (367.83,40.09) and (384.4,46.95) .. (384.45,55.65) .. controls (384.51,64.35) and (368.04,71.6) .. (347.66,71.85) .. controls (327.29,72.09) and (310.72,65.23) .. (310.67,56.53) -- cycle ;
\draw  [draw opacity=0][fill={rgb, 255:red, 223; green, 183; blue, 114 }  ,fill opacity=0.7 ] (310.93,180.73) .. controls (313,150.53) and (328.94,127.14) .. (348.11,127.42) .. controls (366.85,127.69) and (382.17,150.46) .. (384.37,179.73) -- (347.68,187.21) -- cycle ; \draw  [color={rgb, 255:red, 0; green, 0; blue, 0 }  ,draw opacity=0 ] (310.93,180.73) .. controls (313,150.53) and (328.94,127.14) .. (348.11,127.42) .. controls (366.85,127.69) and (382.17,150.46) .. (384.37,179.73) ;  
\draw  [color={rgb, 255:red, 223; green, 183; blue, 114 }  ,draw opacity=0.67 ][fill={rgb, 255:red, 255; green, 255; blue, 255 }  ,fill opacity=1 ] (310.57,180.32) .. controls (310.51,171.62) and (326.98,164.37) .. (347.36,164.12) .. controls (367.73,163.88) and (384.3,170.74) .. (384.35,179.45) .. controls (384.41,188.15) and (367.94,195.4) .. (347.56,195.64) .. controls (327.19,195.89) and (310.62,189.03) .. (310.57,180.32) -- cycle ;
\draw  [color={rgb, 255:red, 223; green, 183; blue, 114 }  ,draw opacity=1 ][fill={rgb, 255:red, 223; green, 183; blue, 114 }  ,fill opacity=0.7 ] (384.73,179.51) .. controls (384.8,188.21) and (368.34,195.5) .. (347.96,195.78) .. controls (327.59,196.06) and (311.01,189.23) .. (310.94,180.53) .. controls (310.87,171.82) and (327.33,164.53) .. (347.71,164.25) .. controls (368.09,163.97) and (384.66,170.8) .. (384.73,179.51) -- cycle ;
\draw  [color={rgb, 255:red, 223; green, 183; blue, 114 }  ,draw opacity=1 ][fill={rgb, 255:red, 223; green, 183; blue, 114 }  ,fill opacity=0.27 ] (384.45,55.51) .. controls (384.52,64.22) and (368.06,71.5) .. (347.69,71.78) .. controls (327.31,72.06) and (310.73,65.24) .. (310.66,56.53) .. controls (310.59,47.82) and (327.06,40.54) .. (347.43,40.26) .. controls (367.81,39.98) and (384.38,46.81) .. (384.45,55.51) -- cycle ;
\draw  [color={rgb, 255:red, 0; green, 0; blue, 0 }  ,draw opacity=0 ][fill={rgb, 255:red, 223; green, 183; blue, 114 }  ,fill opacity=0.7 ] (480.74,114.98) .. controls (480.74,94.21) and (498.26,77.38) .. (519.87,77.38) .. controls (541.49,77.38) and (559.01,94.21) .. (559.01,114.98) .. controls (559.01,135.74) and (541.49,152.57) .. (519.87,152.57) .. controls (498.26,152.57) and (480.74,135.74) .. (480.74,114.98) -- cycle ;
\draw  [color={rgb, 255:red, 208; green, 2; blue, 27 }  ,draw opacity=0.78 ][fill={rgb, 255:red, 223; green, 183; blue, 114 }  ,fill opacity=0 ] (559,113.94) .. controls (559.05,119.57) and (541.57,124.37) .. (519.96,124.66) .. controls (498.34,124.94) and (480.79,120.61) .. (480.74,114.98) .. controls (480.69,109.34) and (498.17,104.54) .. (519.78,104.26) .. controls (541.4,103.97) and (558.95,108.3) .. (559,113.94) -- cycle ;

\draw (343.17,18.46) node [anchor=north west][inner sep=0.75pt]  [font=\small,color={rgb, 255:red, 223; green, 183; blue, 114 }  ,opacity=1 ]  {$J$};
\draw (337.69,200.37) node [anchor=north west][inner sep=0.75pt]  [font=\small,color={rgb, 255:red, 223; green, 183; blue, 114 }  ,opacity=1 ]  {$J$};
\draw (457.66,106.4) node [anchor=north west][inner sep=0.75pt]  [font=\small,color={rgb, 255:red, 208; green, 2; blue, 27 }  ,opacity=0.7 ]  {$K$};
\draw (420,93.4) node [anchor=north west][inner sep=0.75pt]  [font=\Large,color={rgb, 255:red, 208; green, 2; blue, 27 }  ,opacity=0.7 ]  {$\sum\limits_{K}$};
\draw (571.99,92.74) node [anchor=north west][inner sep=0.75pt]  [font=\LARGE]  {$)$};
\draw (579,87.4) node [anchor=north west][inner sep=0.75pt]  [font=\scriptsize]  {$-1$};
\draw (400.99,92.74) node [anchor=north west][inner sep=0.75pt]  [font=\LARGE]  {$($};
\end{tikzpicture}
\end{equation}
Where the last factor is the inverse norm of the HH state. This is the same result one would get from the standard properly normalized Hartle-Hawking calculation. This, in turn, means that the no-boundary proposal can be used to estimate probabilities. In particular, once we put a QFT on the fixed gravitational background and we compute the POVM, we get the same result that we would get from the naive application of the wavefunction of the universe, which gives correlators in the Bunch-Davies vacuum. We also study whether our POVM can solve the problem of large overlaps between different states. We do this by asking whether the POVM can distinguish efficiently between different states. This is true when the probability
\begin{align}
P_{I}(M_J)= \frac{\braket{I|M_J|I}}{\braket{I|I}}
\end{align}
is small for $I\neq J$. We find that the only regime where this is true is the canonical gravity regime, where the disconnected contribution is small. Nevertheless, in this regime our result \eqref{eq:intromainHH} is still non-trivial and differs from what one obtains with a naive projection.

We then generalize the PGM construction to all orders in the bulk topological expansion using combinatorial methods. Our derivation does not rely on a specific model and is for sure valid in topological models such as that of \cite{Marolf_2020}. We expect this construction to work, perhaps with slight modifications, in more general models that admit a controlled topological expansion.

Finally, we show that the PGM also gives reasonable results in the statistical interpretation of the GPI; in particular, we find that the PGM evaluated in the no-boundary state gives a result compatible with the fundamental Hilbert space being one-dimensional. Unfortunately, this means that there is no way to get non-trivial probabilities from the statistical approach without introducing additional ingredients such as observers.

We conclude with a discussion of the results and future directions.

\section{Probabilities with the gravitational path integral}
In this section, we propose a new method for evaluating probabilities when overlaps of states $\braket{I|J}$ are defined through a gravitational path integral that includes all possible bulk topologies and geometries that have $I,J$ as their only boundary conditions. For the sake of generality, we will keep our discussion relatively abstract in this section. In particular, we will not specify a theory yet. The aim is to offer a general framework, slight modifications of which apply to multiple relevant theories. Specific examples will be discussed in the next chapter.

When one computes such overlaps and considers the universe to be spatially compact, the simplest topology that contributes to the overlap is the cylinder. To start with, we will study the case where the only addition to this is the disconnected contribution coming from two copies of the cap (or disk) topology (the HH state). If the theory admits a controlled topological expansion, as JT gravity does, these are the leading contributions. In more complicated situations, as in four-dimensional examples, we can motivate this choice by arguing that it is hard to find saddles of the path integral that have more complicated bulk topology, so we expect their contribution to be subleading in the semiclassical regime.

The derivation can be extended to arbitrary genus in theories that admit a topological expansion; details on this construction will be discussed in section \ref{sec:allhandles}.
\subsection{Cutting/Gluing rules and resolution of the identity}\label{sec:nohandle}
In the BUFT approach, generic states in the full Hilbert space consist of multiple disconnected universes. In this work, we restrict our attention to the subspace spanned by single-universe\footnote{This assumes that we have access to the global information about the universe's state. The realistic scenario is instead one in which we observe only a few Hubble patches of a given Cauchy surface. One should therefore trace over what can happen in unobserved regions, including possibly disconnected universes. It would be interesting to see how including this trace modifies our construction.} states
$\ket{J}$,
where $J$ denotes the boundary conditions of all fields (apart from the clock, which is completely fixed for all states). To simplify matters, we also temporarily take the labels $J$ to be discrete. If they are continuous, the sums can be replaced by integrals with an appropriately defined measure. Since we mostly work with reflection-invariant theories, the bra state corresponding to a ket is specified by acting with time-reversal on all its boundary conditions \cite{witten2025brasketseuclideanpath}. In other words, if the symmetric inner product is denoted by $(~,~)$, then
\begin{equation}\braket{J|I}=(TJ,I)\end{equation}
where $T$ is the time-reversal operator. 

Within the single-universe subspace, we make two important assumptions. The first is that the inner product $\braket{J|I}$ between two single-universe states is computed by summing over all geometries and topologies (with no handles for now) that have $I$ and $J$ as boundary conditions, including also a generic contribution from all closed disconnected topologies. Diagrammatically, we denote the no-handle expansion of $\braket{J|I}$ by
\begin{equation}\label{eq:BUFTexpansion}
\begin{tikzpicture}[x=0.75pt,y=0.75pt,yscale=-1,xscale=1]

\draw  [color={rgb, 255:red, 0; green, 0; blue, 0 }  ,draw opacity=0 ][fill={rgb, 255:red, 223; green, 183; blue, 114 }  ,fill opacity=0.7 ] (259.96,73.37) -- (259.96,158.72) .. controls (259.96,162.82) and (248.87,166.15) .. (235.19,166.15) .. controls (221.52,166.15) and (210.43,162.82) .. (210.43,158.72) -- (210.43,73.37) .. controls (210.43,69.26) and (221.52,65.94) .. (235.19,65.94) .. controls (248.87,65.94) and (259.96,69.26) .. (259.96,73.37) .. controls (259.96,77.47) and (248.87,80.8) .. (235.19,80.8) .. controls (221.52,80.8) and (210.43,77.47) .. (210.43,73.37) ;
\draw  [draw opacity=0][fill={rgb, 255:red, 223; green, 183; blue, 114 }  ,fill opacity=0.7 ] (138.72,73.2) .. controls (137.27,92.67) and (126.58,107.72) .. (113.76,107.51) .. controls (101.25,107.32) and (91.03,92.66) .. (89.53,73.81) -- (114.12,68.83) -- cycle ; \draw  [color={rgb, 255:red, 0; green, 0; blue, 0 }  ,draw opacity=0 ] (138.72,73.2) .. controls (137.27,92.67) and (126.58,107.72) .. (113.76,107.51) .. controls (101.25,107.32) and (91.03,92.66) .. (89.53,73.81) ;  
\draw  [color={rgb, 255:red, 223; green, 183; blue, 114 }  ,draw opacity=0.67 ][fill={rgb, 255:red, 255; green, 255; blue, 255 }  ,fill opacity=1 ] (89.32,73.27) .. controls (89.28,67.64) and (100.32,62.94) .. (113.97,62.79) .. controls (127.62,62.63) and (138.72,67.07) .. (138.76,72.7) .. controls (138.8,78.33) and (127.76,83.03) .. (114.11,83.18) .. controls (100.45,83.34) and (89.36,78.9) .. (89.32,73.27) -- cycle ;
\draw  [draw opacity=0][fill={rgb, 255:red, 223; green, 183; blue, 114 }  ,fill opacity=0.7 ] (89.51,153.5) .. controls (90.93,134.03) and (101.59,118.96) .. (114.41,119.14) .. controls (126.92,119.32) and (137.16,133.95) .. (138.69,152.8) -- (114.12,157.83) -- cycle ; \draw  [color={rgb, 255:red, 0; green, 0; blue, 0 }  ,draw opacity=0 ] (89.51,153.5) .. controls (90.93,134.03) and (101.59,118.96) .. (114.41,119.14) .. controls (126.92,119.32) and (137.16,133.95) .. (138.69,152.8) ;  
\draw  [color={rgb, 255:red, 223; green, 183; blue, 114 }  ,draw opacity=0.67 ][fill={rgb, 255:red, 255; green, 255; blue, 255 }  ,fill opacity=1 ] (89.25,153.37) .. controls (89.22,147.74) and (100.25,143.05) .. (113.91,142.89) .. controls (127.56,142.73) and (138.66,147.17) .. (138.69,152.8) .. controls (138.73,158.44) and (127.69,163.13) .. (114.04,163.29) .. controls (100.39,163.44) and (89.29,159.01) .. (89.25,153.37) -- cycle ;
\draw  [color={rgb, 255:red, 223; green, 183; blue, 114 }  ,draw opacity=1 ][fill={rgb, 255:red, 223; green, 183; blue, 114 }  ,fill opacity=0.7 ] (138.94,152.85) .. controls (138.99,158.48) and (127.96,163.19) .. (114.31,163.37) .. controls (100.66,163.55) and (89.55,159.13) .. (89.51,153.5) .. controls (89.46,147.87) and (100.49,143.16) .. (114.14,142.98) .. controls (127.79,142.79) and (138.9,147.21) .. (138.94,152.85) -- cycle ;
\draw  [color={rgb, 255:red, 223; green, 183; blue, 114 }  ,draw opacity=1 ][fill={rgb, 255:red, 223; green, 183; blue, 114 }  ,fill opacity=0.27 ] (138.76,72.61) .. controls (138.81,78.25) and (127.78,82.96) .. (114.12,83.14) .. controls (100.47,83.32) and (89.37,78.9) .. (89.32,73.27) .. controls (89.27,67.64) and (100.3,62.92) .. (113.95,62.74) .. controls (127.61,62.56) and (138.71,66.98) .. (138.76,72.61) -- cycle ;
\draw  [color={rgb, 255:red, 223; green, 183; blue, 114 }  ,draw opacity=0.67 ][fill={rgb, 255:red, 255; green, 255; blue, 255 }  ,fill opacity=1 ] (210.41,70.88) .. controls (210.37,65.25) and (221.41,60.56) .. (235.06,60.4) .. controls (248.71,60.24) and (259.81,64.68) .. (259.85,70.31) .. controls (259.88,75.95) and (248.85,80.64) .. (235.19,80.8) .. controls (221.54,80.95) and (210.44,76.51) .. (210.41,70.88) -- cycle ;
\draw  [color={rgb, 255:red, 223; green, 183; blue, 114 }  ,draw opacity=1 ][fill={rgb, 255:red, 223; green, 183; blue, 114 }  ,fill opacity=0.27 ] (259.85,70.31) .. controls (259.89,75.95) and (248.86,80.66) .. (235.21,80.84) .. controls (221.56,81.02) and (210.45,76.6) .. (210.41,70.97) .. controls (210.36,65.34) and (221.39,60.62) .. (235.04,60.44) .. controls (248.69,60.26) and (259.8,64.68) .. (259.85,70.31) -- cycle ;
\draw  [color={rgb, 255:red, 223; green, 183; blue, 114 }  ,draw opacity=0.67 ][fill={rgb, 255:red, 255; green, 255; blue, 255 }  ,fill opacity=1 ] (210.52,159.29) .. controls (210.48,153.66) and (221.52,148.97) .. (235.17,148.81) .. controls (248.82,148.65) and (259.92,153.09) .. (259.96,158.72) .. controls (259.99,164.35) and (248.96,169.05) .. (235.3,169.21) .. controls (221.65,169.36) and (210.55,164.92) .. (210.52,159.29) -- cycle ;
\draw  [color={rgb, 255:red, 223; green, 183; blue, 114 }  ,draw opacity=1 ][fill={rgb, 255:red, 223; green, 183; blue, 114 }  ,fill opacity=0.64 ] (259.97,158.68) .. controls (260.02,164.31) and (248.99,169.02) .. (235.34,169.2) .. controls (221.69,169.39) and (210.58,164.97) .. (210.54,159.33) .. controls (210.49,153.7) and (221.52,148.99) .. (235.17,148.81) .. controls (248.82,148.63) and (259.93,153.05) .. (259.97,158.68) -- cycle ;
\draw    (72.42,53.22) -- (72.42,172.22) ;
\draw    (72.42,53.22) -- (87.42,53.22) ;
\draw    (72.42,172.22) -- (87.42,172.22) ;
\draw    (292.35,173.22) -- (292.49,54.22) ;
\draw    (292.35,173.22) -- (277.35,173.21) ;
\draw    (292.49,54.22) -- (277.49,54.21) ;
\draw  [color={rgb, 255:red, 0; green, 0; blue, 0 }  ,draw opacity=0 ][fill={rgb, 255:red, 223; green, 183; blue, 114 }  ,fill opacity=0.7 ] (364.74,118.77) .. controls (364.74,103.98) and (376.67,91.98) .. (391.39,91.98) .. controls (406.1,91.98) and (418.03,103.98) .. (418.03,118.77) .. controls (418.03,133.57) and (406.1,145.57) .. (391.39,145.57) .. controls (376.67,145.57) and (364.74,133.57) .. (364.74,118.77) -- cycle ;

\draw (230.29,171.62) node [anchor=north west][inner sep=0.75pt]  [font=\footnotesize,color={rgb, 255:red, 223; green, 183; blue, 114 }  ,opacity=1 ]  {$I$};
\draw (232.07,46.11) node [anchor=north west][inner sep=0.75pt]  [font=\small,color={rgb, 255:red, 223; green, 183; blue, 114 }  ,opacity=1 ]  {$J$};
\draw (109.47,48.01) node [anchor=north west][inner sep=0.75pt]  [font=\small,color={rgb, 255:red, 223; green, 183; blue, 114 }  ,opacity=1 ]  {$J$};
\draw (108.47,165.01) node [anchor=north west][inner sep=0.75pt]  [font=\small,color={rgb, 255:red, 223; green, 183; blue, 114 }  ,opacity=1 ]  {$I$};
\draw (327.82,107.62) node [anchor=north west][inner sep=0.75pt]    {$\text{exp(}$};
\draw (425.82,107.62) node [anchor=north west][inner sep=0.75pt]    {$\text{)}$};
\draw (300.82,112.02) node [anchor=north west][inner sep=0.75pt]  [font=\footnotesize]  {$\times $};
\draw (168.27,104.66) node [anchor=north west][inner sep=0.75pt]  [font=\normalsize]  {$+$};
\end{tikzpicture}
\end{equation}
Note that at this level, individual diagrams are supposed to capture all contributions coming from their respective topologies. For example, the dominant saddle for the cap topology might be the HH state, which consists of a Euclidean cap and a Lorentzian expanding region. The sphere in this equation denotes the sum of all the contributions to the path integral that have no boundary at all; we do not need to compute it since it will cancel in the probabilities we construct. Note that once we truncate the expansion of the overlap $\braket{J|I}$ in this way, it will no longer be invariant under generic unitary transformations of the states. This is due to the cap terms that mix every $\ket{I}$ with $\ket{\emptyset}$, which has become a preferred state.

The second assumption is that the correct procedure to cut and glue the gravitational path integral is implemented by choosing a unique slice on each topology and then summing over all field values along it. For example,
\begin{equation}\label{gluingrules}\begin{tikzpicture}[x=0.75pt,y=0.75pt,yscale=-1,xscale=1]

\draw  [color={rgb, 255:red, 0; green, 0; blue, 0 }  ,draw opacity=0 ][fill={rgb, 255:red, 223; green, 183; blue, 114 }  ,fill opacity=0.7 ] (132.79,114.14) -- (132.79,199.5) .. controls (132.79,203.6) and (121.71,206.93) .. (108.03,206.93) .. controls (94.35,206.93) and (83.27,203.6) .. (83.27,199.5) -- (83.27,114.14) .. controls (83.27,110.04) and (94.35,106.71) .. (108.03,106.71) .. controls (121.71,106.71) and (132.79,110.04) .. (132.79,114.14) .. controls (132.79,118.25) and (121.71,121.57) .. (108.03,121.57) .. controls (94.35,121.57) and (83.27,118.25) .. (83.27,114.14) ;
\draw  [color={rgb, 255:red, 223; green, 183; blue, 114 }  ,draw opacity=0.67 ][fill={rgb, 255:red, 255; green, 255; blue, 255 }  ,fill opacity=1 ] (83.24,111.66) .. controls (83.21,106.03) and (94.24,101.33) .. (107.9,101.18) .. controls (121.55,101.02) and (132.65,105.46) .. (132.68,111.09) .. controls (132.72,116.72) and (121.68,121.42) .. (108.03,121.57) .. controls (94.38,121.73) and (83.28,117.29) .. (83.24,111.66) -- cycle ;
\draw  [color={rgb, 255:red, 223; green, 183; blue, 114 }  ,draw opacity=1 ][fill={rgb, 255:red, 223; green, 183; blue, 114 }  ,fill opacity=0.27 ] (132.68,111.09) .. controls (132.73,116.72) and (121.7,121.43) .. (108.05,121.62) .. controls (94.4,121.8) and (83.29,117.38) .. (83.24,111.74) .. controls (83.2,106.11) and (94.23,101.4) .. (107.88,101.22) .. controls (121.53,101.04) and (132.64,105.46) .. (132.68,111.09) -- cycle ;
\draw  [color={rgb, 255:red, 223; green, 183; blue, 114 }  ,draw opacity=0.67 ][fill={rgb, 255:red, 255; green, 255; blue, 255 }  ,fill opacity=1 ] (83.35,200.07) .. controls (83.32,194.43) and (94.35,189.74) .. (108.01,189.58) .. controls (121.66,189.43) and (132.76,193.87) .. (132.79,199.5) .. controls (132.83,205.13) and (121.79,209.82) .. (108.14,209.98) .. controls (94.49,210.14) and (83.39,205.7) .. (83.35,200.07) -- cycle ;
\draw  [color={rgb, 255:red, 223; green, 183; blue, 114 }  ,draw opacity=1 ][fill={rgb, 255:red, 223; green, 183; blue, 114 }  ,fill opacity=0.64 ] (132.81,199.45) .. controls (132.86,205.09) and (121.83,209.8) .. (108.18,209.98) .. controls (94.52,210.16) and (83.42,205.74) .. (83.37,200.11) .. controls (83.32,194.48) and (94.35,189.77) .. (108.01,189.58) .. controls (121.66,189.4) and (132.76,193.82) .. (132.81,199.45) -- cycle ;
\draw  [color={rgb, 255:red, 208; green, 2; blue, 27 }  ,draw opacity=0.78 ][fill={rgb, 255:red, 223; green, 183; blue, 114 }  ,fill opacity=0 ] (132.68,158.09) .. controls (132.73,163.72) and (121.7,168.43) .. (108.05,168.62) .. controls (94.4,168.8) and (83.29,164.38) .. (83.24,158.74) .. controls (83.2,153.11) and (94.23,148.4) .. (107.88,148.22) .. controls (121.53,148.04) and (132.64,152.46) .. (132.68,158.09) -- cycle ;
\draw  [color={rgb, 255:red, 0; green, 0; blue, 0 }  ,draw opacity=0 ][fill={rgb, 255:red, 223; green, 183; blue, 114 }  ,fill opacity=0.7 ] (228.79,112.14) -- (228.79,197.5) .. controls (228.79,201.6) and (217.71,204.93) .. (204.03,204.93) .. controls (190.35,204.93) and (179.27,201.6) .. (179.27,197.5) -- (179.27,112.14) .. controls (179.27,108.04) and (190.35,104.71) .. (204.03,104.71) .. controls (217.71,104.71) and (228.79,108.04) .. (228.79,112.14) .. controls (228.79,116.25) and (217.71,119.57) .. (204.03,119.57) .. controls (190.35,119.57) and (179.27,116.25) .. (179.27,112.14) ;
\draw  [color={rgb, 255:red, 223; green, 183; blue, 114 }  ,draw opacity=0.67 ][fill={rgb, 255:red, 255; green, 255; blue, 255 }  ,fill opacity=1 ] (179.24,109.66) .. controls (179.21,104.03) and (190.24,99.33) .. (203.9,99.18) .. controls (217.55,99.02) and (228.65,103.46) .. (228.68,109.09) .. controls (228.72,114.72) and (217.68,119.42) .. (204.03,119.57) .. controls (190.38,119.73) and (179.28,115.29) .. (179.24,109.66) -- cycle ;
\draw  [color={rgb, 255:red, 223; green, 183; blue, 114 }  ,draw opacity=1 ][fill={rgb, 255:red, 223; green, 183; blue, 114 }  ,fill opacity=0.27 ] (228.68,109.09) .. controls (228.73,114.72) and (217.7,119.43) .. (204.05,119.62) .. controls (190.4,119.8) and (179.29,115.38) .. (179.24,109.74) .. controls (179.2,104.11) and (190.23,99.4) .. (203.88,99.22) .. controls (217.53,99.04) and (228.64,103.46) .. (228.68,109.09) -- cycle ;
\draw  [color={rgb, 255:red, 223; green, 183; blue, 114 }  ,draw opacity=0.67 ][fill={rgb, 255:red, 255; green, 255; blue, 255 }  ,fill opacity=1 ] (179.35,198.07) .. controls (179.32,192.43) and (190.35,187.74) .. (204.01,187.58) .. controls (217.66,187.43) and (228.76,191.87) .. (228.79,197.5) .. controls (228.83,203.13) and (217.79,207.82) .. (204.14,207.98) .. controls (190.49,208.14) and (179.39,203.7) .. (179.35,198.07) -- cycle ;
\draw  [color={rgb, 255:red, 223; green, 183; blue, 114 }  ,draw opacity=1 ][fill={rgb, 255:red, 223; green, 183; blue, 114 }  ,fill opacity=0.64 ] (228.81,197.45) .. controls (228.86,203.09) and (217.83,207.8) .. (204.18,207.98) .. controls (190.52,208.16) and (179.42,203.74) .. (179.37,198.11) .. controls (179.32,192.48) and (190.35,187.77) .. (204.01,187.58) .. controls (217.66,187.4) and (228.76,191.82) .. (228.81,197.45) -- cycle ;
\draw  [draw opacity=0][fill={rgb, 255:red, 223; green, 183; blue, 114 }  ,fill opacity=0.7 ] (430.09,188.95) .. controls (428.73,216.06) and (416.82,237.15) .. (402.5,236.87) .. controls (388.44,236.59) and (377.02,215.85) .. (375.69,189.42) -- (402.89,184.01) -- cycle ; \draw  [color={rgb, 255:red, 0; green, 0; blue, 0 }  ,draw opacity=0 ] (430.09,188.95) .. controls (428.73,216.06) and (416.82,237.15) .. (402.5,236.87) .. controls (388.44,236.59) and (377.02,215.85) .. (375.69,189.42) ;  
\draw  [color={rgb, 255:red, 223; green, 183; blue, 114 }  ,draw opacity=0 ][fill={rgb, 255:red, 255; green, 255; blue, 255 }  ,fill opacity=1 ] (375.71,189.91) .. controls (375.67,182.22) and (387.85,175.8) .. (402.91,175.59) .. controls (417.97,175.37) and (430.21,181.44) .. (430.25,189.13) .. controls (430.29,196.83) and (418.11,203.24) .. (403.05,203.46) .. controls (387.99,203.67) and (375.75,197.61) .. (375.71,189.91) -- cycle ;
\draw  [color={rgb, 255:red, 0; green, 0; blue, 0 }  ,draw opacity=0 ][fill={rgb, 255:red, 223; green, 183; blue, 114 }  ,fill opacity=0.7 ] (430.01,111.33) -- (430.01,195.37) .. controls (430.01,199.84) and (417.94,203.46) .. (403.05,203.46) .. controls (388.16,203.46) and (376.09,199.84) .. (376.09,195.37) -- (376.09,111.33) .. controls (376.09,106.87) and (388.16,103.24) .. (403.05,103.24) .. controls (417.94,103.24) and (430.01,106.87) .. (430.01,111.33) .. controls (430.01,115.8) and (417.94,119.42) .. (403.05,119.42) .. controls (388.16,119.42) and (376.09,115.8) .. (376.09,111.33) ;
\draw  [color={rgb, 255:red, 223; green, 183; blue, 114 }  ,draw opacity=0.67 ][fill={rgb, 255:red, 255; green, 255; blue, 255 }  ,fill opacity=1 ] (375.24,107.66) .. controls (375.2,102.03) and (387.22,97.33) .. (402.08,97.17) .. controls (416.95,97.02) and (429.03,101.45) .. (429.07,107.09) .. controls (429.11,112.72) and (417.1,117.42) .. (402.23,117.57) .. controls (387.37,117.73) and (375.29,113.29) .. (375.24,107.66) -- cycle ;
\draw  [color={rgb, 255:red, 223; green, 183; blue, 114 }  ,draw opacity=1 ][fill={rgb, 255:red, 223; green, 183; blue, 114 }  ,fill opacity=0.27 ] (429.07,107.09) .. controls (429.12,112.72) and (417.12,117.43) .. (402.25,117.61) .. controls (387.39,117.79) and (375.29,113.37) .. (375.24,107.74) .. controls (375.19,102.11) and (387.2,97.4) .. (402.07,97.22) .. controls (416.93,97.04) and (429.02,101.46) .. (429.07,107.09) -- cycle ;
\draw  [draw opacity=0][fill={rgb, 255:red, 223; green, 183; blue, 114 }  ,fill opacity=0.7 ] (556.09,135.95) .. controls (554.73,163.06) and (542.82,184.15) .. (528.5,183.87) .. controls (514.44,183.59) and (503.02,162.85) .. (501.69,136.42) -- (528.89,131.01) -- cycle ; \draw  [color={rgb, 255:red, 0; green, 0; blue, 0 }  ,draw opacity=0 ] (556.09,135.95) .. controls (554.73,163.06) and (542.82,184.15) .. (528.5,183.87) .. controls (514.44,183.59) and (503.02,162.85) .. (501.69,136.42) ;  
\draw  [color={rgb, 255:red, 223; green, 183; blue, 114 }  ,draw opacity=0 ][fill={rgb, 255:red, 255; green, 255; blue, 255 }  ,fill opacity=1 ] (501.71,136.91) .. controls (501.67,129.22) and (513.85,122.8) .. (528.91,122.59) .. controls (543.97,122.37) and (556.21,128.44) .. (556.25,136.13) .. controls (556.29,143.83) and (544.11,150.24) .. (529.05,150.46) .. controls (513.99,150.67) and (501.75,144.61) .. (501.71,136.91) -- cycle ;
\draw  [color={rgb, 255:red, 223; green, 183; blue, 114 }  ,draw opacity=1 ][fill={rgb, 255:red, 223; green, 183; blue, 114 }  ,fill opacity=0.27 ] (501.53,137.08) .. controls (501.49,129.38) and (513.67,122.97) .. (528.73,122.76) .. controls (543.79,122.54) and (556.03,128.6) .. (556.07,136.3) .. controls (556.11,144) and (543.93,150.41) .. (528.87,150.62) .. controls (513.81,150.84) and (501.57,144.78) .. (501.53,137.08) -- cycle ;
\draw  [color={rgb, 255:red, 208; green, 2; blue, 27 }  ,draw opacity=0.78 ][fill={rgb, 255:red, 223; green, 183; blue, 114 }  ,fill opacity=0 ] (430.28,192.9) .. controls (430.33,198.53) and (418.16,203.26) .. (403.1,203.46) .. controls (388.04,203.66) and (375.79,199.25) .. (375.74,193.62) .. controls (375.69,187.99) and (387.86,183.26) .. (402.92,183.06) .. controls (417.98,182.86) and (430.23,187.26) .. (430.28,192.9) -- cycle ;

\draw (102.13,212.4) node [anchor=north west][inner sep=0.75pt]  [font=\footnotesize,color={rgb, 255:red, 223; green, 183; blue, 114 }  ,opacity=1 ]  {$I$};
\draw (103.9,86.88) node [anchor=north west][inner sep=0.75pt]  [font=\small,color={rgb, 255:red, 223; green, 183; blue, 114 }  ,opacity=1 ]  {$J$};
\draw (24.66,136.4) node [anchor=north west][inner sep=0.75pt]  [font=\LARGE,color={rgb, 255:red, 208; green, 2; blue, 27 }  ,opacity=0.7 ]  {$\sum\limits_{K}$};
\draw (65.66,151.4) node [anchor=north west][inner sep=0.75pt]  [font=\small,color={rgb, 255:red, 208; green, 2; blue, 27 }  ,opacity=0.7 ]  {$K$};
\draw (149.66,148.4) node [anchor=north west][inner sep=0.75pt]    {$=$};
\draw (199.13,210.4) node [anchor=north west][inner sep=0.75pt]  [font=\footnotesize,color={rgb, 255:red, 223; green, 183; blue, 114 }  ,opacity=1 ]  {$I$};
\draw (199.9,84.88) node [anchor=north west][inner sep=0.75pt]  [font=\small,color={rgb, 255:red, 223; green, 183; blue, 114 }  ,opacity=1 ]  {$J$};
\draw (399.54,82.88) node [anchor=north west][inner sep=0.75pt]  [font=\small,color={rgb, 255:red, 223; green, 183; blue, 114 }  ,opacity=1 ]  {$J$};
\draw (524.54,107.88) node [anchor=north west][inner sep=0.75pt]  [font=\small,color={rgb, 255:red, 223; green, 183; blue, 114 }  ,opacity=1 ]  {$J$};
\draw (325,140.4) node [anchor=north west][inner sep=0.75pt]  [font=\LARGE,color={rgb, 255:red, 208; green, 2; blue, 27 }  ,opacity=0.7 ]  {$\sum\limits_{K}$};
\draw (359.66,187.4) node [anchor=north west][inner sep=0.75pt]  [font=\small,color={rgb, 255:red, 208; green, 2; blue, 27 }  ,opacity=0.7 ]  {$K$};
\draw (456.66,148.4) node [anchor=north west][inner sep=0.75pt]    {$=$};
\end{tikzpicture}
\end{equation}
Let us elaborate further on this point. To glue and cut the gravitational path integral consistently along a Lorentzian slice, one has to divide by the volume of the diffeomorphism group that acts on that slice \cite{Cotler:2026jdz}, as is particularly manifest in group-averaging approaches to quantum gravity \cite{marolf2000groupaveragingrefinedalgebraic,Held:2025mai}. If some of the degrees of freedom can be treated as a clock, then this is most easily done by fixing its value and integrating
over the rest of the degrees of freedom $K$ along the cut, all while imposing the gravitational constraints\footnote{Our approach is somewhat connected to the recently introduced group-averaged baby universe field theory \cite{chen2026groupaveragedbabyuniversefield}.
The main difference between our approaches is that, whereas they attempt to define the path integral by integrating over a defining Lorentzian contour, we do not make any assumption about how to get these contributions from any defining contour. Semiclassically, this means that we consider all possible saddle points, including Lorentzian as well as complex ones.}. This is the situation we consider in this work. In the case of a continuous theory, the measure of integration for cutting and gluing the GPI can be determined by gauge-fixing the formal identity on the cylinder.

In the case where the geometries are complex, one could worry about caveats related to the mismatch between the Lorentzian ultra-local pairing and its Euclidean counterpart \cite{Cotler:2026jdz}. We expect our derivation to work (perhaps with slight modifications) unaffected by these subtleties. However, in the setup of this section, we can avoid these issues by working at a large enough value of the clock field, for which the geometry close to the Cauchy slice is Lorentzian.

In the late-time regime, where we can treat the universe semiclassically, it is reasonable to assume that when the cylinder denotes purely Lorentzian evolution, its contribution to the overlap should be proportional to $\delta_{IJ}$, since for equal clock values the only semiclassical solution is the one where the boundary conditions coincide. This is the case we will see in our examples later on\footnote{\label{footnote:deltaij}
This has been shown rigorously in dS JT gravity \cite{held2025hilbertspacesitterjt, Held:2025mai}, but one expects it to be true more generally.}. If one works in this regime, the gluing rule holds trivially.

By construction, the resolution of the identity on the single-universe subspace is
\begin{equation}
1_{\{J\}}=\sum\limits_{I,J}\ket{I}(G^{-1})_{IJ}\bra{J}
\end{equation}
where $(G^{-1})_{IJ}$ is the inverse of the Gram matrix $G_{IJ}=\braket{I|J}$. To calculate the inverse, we will first find an explicit formula for $(G^n)_{IJ}$ and then analytically continue in $n$. All we will need to use are the gluing rules and the following relation
\begin{equation}\label{eq:gram-power-definition}(G^n)_{IJ}=\sum\limits_{K_1,K_2,\dots K_{n-1}} \braket{I|K_1}\braket{K_1|K_2}\dots \braket{K_{n-1}|J}.
\end{equation}
We will henceforth denote the cylinder with upper boundary condition $I$ and lower boundary condition $J$ by $C_0(I,J)$, the cap with boundary condition $I$ by $\psi_0(I)$, the contribution from the closed surfaces by $\Sigma$, and the norm of the HH state by $N_0$\footnote{It is tempting to claim that the leading contribution in $\Sigma$, the sphere partition function, is equal to the norm of the HH state $N_0$. However, this equality has been put into question recently \cite{Cotler:2025gui}. Our construction does not depend on this mismatch, since $\Sigma$ will cancel from all the observables we consider.}. We also define the projector $D_{IJ}\coloneqq N_0^{-1}\psi_0(I)\psi_0^*(J) $. Let us begin with the case $n=1$, shown diagrammatically in eq. \eqref{eq:BUFTexpansion}:
\begin{equation}
    G_{IJ}=\big(C_0(I,J)+\psi_0(I)\psi_0^*(J)\big)e^{\Sigma}
\end{equation}
or as a matrix equation
\begin{equation}
    \mathbb{G}=\big(\mathbb{C}_0+N_0\mathbb{D}\big)e^{\Sigma}
\end{equation}
The gluing rules (\ref{gluingrules}) can be rephrased in matrix language as
\begin{equation}\label{matrixglueingrules}
   \mathbb{ C}_0^2=\mathbb{C}_0~~~~~ \mathbb{C}_0 \mathbb{D}=\mathbb{D}
\end{equation}
Then for any $n\in \mathbb{N}$, we have
\begin{equation}
    \mathbb{G}^n=\big(\mathbb{C}_0+N_0\mathbb{D}\big)^n e^{n\Sigma}=e^{n\Sigma}\sum_{i=0}^n \binom{n}{i} \mathbb{C}_0^{n-i}N_0^i \mathbb{D}^i
\end{equation}
Using $\mathbb{D}^n=\mathbb{D}$ and the gluing rules (\ref{matrixglueingrules}), we find
\begin{equation}
    \mathbb{G}^n=\big(\mathbb{C}_0+ ((1+N_0)^n-1)\mathbb{D}\big)e^{n\Sigma}
\end{equation}
or in terms of components
\begin{equation}\label{Gnohandles}
    (G^n)_{IJ}=\big(C_0(I,J)+\frac{(1+N_0)^n-1}{N_0}\psi_0(I)\psi_0^*(J)\big)e^{n\Sigma}
\end{equation}
Now, while analytic continuation from the integers to the complex plane usually requires more care, the naive continuation will always be adequate in our applications. So, we will use (\ref{Gnohandles}) for negative integers as well. It is easy to check that (\ref{Gnohandles}) satisfies $\mathbb{G}^n\mathbb{G}^m=\mathbb{G}^{n+m}$ for any $n,m\in\mathbb{R}$ and produces the identity for $n=-1$.
\subsection{Looking for positive operator-valued measures}
In quantum mechanics, we usually choose an orthonormal basis of states $\{\ket{i}\}$ to perform measurements in. Performing a measurement entails choosing a projection to measure with, although in this scenario there is a canonical choice, which is the family ${\{P_i\}}$, where $P_i=\ket{i}\bra{i}$. By virtue of being mutually orthogonal, and since the basis is orthonormal, these projectors can fully distinguish between basis states. Moreover, they can be used to define probabilities in arbitrary states $\ket{\Psi}$ via
\begin{equation}P_i(\Psi)=\frac{\braket{\Psi|P_i|\Psi}}{\braket{\Psi|\Psi}}\end{equation}
Crucially, it is the property $\sum\limits_{i}P_i=1$ that makes this a well-defined probability distribution. 

If, for whatever reason, we insist on working with a non-orthogonal basis, the projectors $\{P_i\}$ are no longer mutually orthogonal and do not sum to the identity. Instead, we have to make measurements with a chosen positive operator-valued measure (POVM) \cite{Davies:1970cf}. In our discrete toy model, this corresponds to some collection of positive semi-definite operators that sum to the identity. While there always exists an optimal POVM that maximizes the success rate in distinguishing basis states, it is usually practically impossible to find a formula for it. Despite that, there is a particularly nice and universal choice of POVM whose error never exceeds twice the error of the optimal POVM: the ``pretty good measurement'' (PGM) \cite{Belavkin01011975,Hausladen:1994amu}. In our context, it is
\begin{equation}M_J=S^{-1/2}\ket{J}\bra{J}S^{-1/2}\end{equation}
where $S=\sum\limits_{J}\ket{J}\bra{J}$. The quantities $M_J$ are manifestly positive-definite\footnote{This relies on the assumption that the inner product of BUFT is positive-definite.}, and they also sum to the identity by construction. Note, however, that the aforementioned identity is the one on the single-universe subspace, since
\begin{equation}
    \sum_{J}M_J=S^{-1/2}\sum_{J}\ket{J}\bra{J}S^{-1/2}=S^{0}=1_{\{J\}}
\end{equation}
where we used equation (\ref{S^nG^n-1}) in the last equality. We can think of $S^{-1/2}$ as orthogonalizing the basis $J$, in the sense that
\begin{equation}\label{JS^{-1}J}\big(\braket{J|S^{-1/2}\big)\big(S^{-1/2}|I}\big)=\braket{J|S^{-1}|I}=(G^0)_{JI}=\delta_{JI}\end{equation}
where we used equation (\ref{G^nS^n-1}) in the second equality and also assumed that the basis $\{\ket{J}\}$ is not overcomplete. Another way to orthogonalize these states was suggested in \cite{abdalla2026consistentevaluationnoboundaryproposal}. Their method amounts to subtracting the no-boundary state from all other states, i.e.,
\begin{equation}
    \ket{\tilde{J}}=\ket{J}-\frac{\braket{\emptyset|J}}{\braket{\emptyset|\emptyset}}\ket{\emptyset}
\end{equation}
As we also comment in Appendix (\ref{app:projecting}), this is generically a different orthogonalization procedure from ours, and, as we would now like to argue, also a less natural one. Firstly, subtracting the no-boundary state introduces multi-universe contributions, and so the states $\{\ket{\tilde{J}}\}$ don't span the single-universe subspace. In contrast, when we orthogonalize, we make explicit use of the single-universe states alone through $S^{-1/2}$, allowing our new basis to span the same subspace as $\{\ket{J}\}$. Additionally, their basis essentially kills the no-boundary proposal by making $\braket{\tilde{J}|\emptyset}=0$ for any $\tilde{J}$. Finally, our orthogonalization corresponds to Löwdin orthogonalization \cite{Lowdin:1955zzb}, which is known to be, among all orthogonalization procedures, the one that changes the basis states the least in a least-squares sense.

Another remark is that the PGM is sensible even if the collection of states $\{\ket{J}\}$ does not span the space, in the sense that $\langle M_J\rangle$ can be interpreted as the probability of a measurement outcome if we interpret $S^{-1}$ as a ``generalized inverse''. The generalized inverse is defined as the ordinary inverse on the sector with nonzero eigenvalues, while the zero eigenvalue sector remains zero. Since we are going to calculate negative powers by analytic continuation from positive powers, our procedure will naturally calculate this generalized inverse.
\subsection{Measuring with the pretty good measurement}
We will now compute the probability
\begin{equation}\label{eq:pgm-probability}P_{\emptyset}(M_J)=\frac{\braket{\emptyset|M_J|\emptyset}}{\braket{\emptyset|1_{\{J\}}|\emptyset}}=\frac{\braket{\emptyset|S^{-1/2}|J}\braket{J|S^{-1/2}|\emptyset}}{\braket{\emptyset|1_{\{J\}}|\emptyset}}\end{equation}
Let us start with the regime where the inner product does not include handles, as in \eqref{eq:BUFTexpansion}. Notice the insertion of the identity of the single-universe subspace in the no-boundary state's overlap with itself in (\ref{eq:pgm-probability}). This is required because, as we discuss further in Appendix (\ref{app:projecting}), the no-boundary state cannot be fully decomposed in terms of single-universe states, while the PGM naturally sums to the identity on the subspace of the latter.

Let us proceed by computing $S^{-1/2}$. The procedure is familiar. We first compute $S^n$ and then analytically continue in $n$. Instead of redoing the combinatorics, we find it more practical to relate $S$ to the Gram matrix
\begin{equation}\label{S^nfullyconnected}S^n=\sum\limits_{K_1,\dots,K_n}\ket{K_1}\braket{K_1|K_2}\dots \braket{K_{n-1}|K_n}\bra{K_n}=\sum\limits_{K_1,K_n} \ket{K_1}(G^{n-1})_{K_1,K_n}\bra{K_n}\end{equation}
From here, another identity that relates the matrix elements of $S^n$ to the Gram matrix, namely equation (\ref{G^nS^n-1}), follows. Given the opportunity, we also remark that, when one deals with non-orthogonal bases, the map between composite operators and matrix elements requires more attention. For details, we refer the reader to Appendix (\ref{app:oddities}).

With that, we can evaluate the expectation value of the PGM in the no-boundary state. Using equations (\ref{Gnohandles}) and (\ref{S^nG^n-1}), we find that the numerator becomes
\begin{multline}
\braket{\emptyset|S^{-1/2}|J}=\sum_{K_1,K_2}\braket{\emptyset|K_1}G^{-3/2}_{K_1K_2}\braket{K_2|J}=\sum_{K} \braket{\emptyset|K} G^{-1/2}_{KJ}\\=\sum_{K}\psi_{0}^{*}(K)\big(C_0(K,J)+D_{KJ}((1+N_0)^{-1/2}-1)\big)e^{\Sigma/2}\\=(1+N_0)^{-1/2} \psi_0^{*}(J) e^{\Sigma/2}
\end{multline}

The norm of the no-boundary state in the single-universe subspace is
\begin{multline}\braket{\emptyset|1_{\{J\}}|\emptyset}=\sum_{I,J}\braket{\emptyset|I}(G^{-1})_{IJ}\braket{J|\emptyset}\\=\sum_{I,J}\psi_{I}^{*}(0) \big(C_0(I,J)+D_{IJ} ((1+N_0)^{-1}-1)\big)\psi_0(J) e^{\Sigma}\\=\frac{N_0}{1+N_0}e^{\Sigma}\end{multline}
Since $N_0$ is usually very large, the discrepancy we find between the full overlap $\braket{\emptyset|\emptyset}=e^{\Sigma}$ and $\braket{\emptyset|1_{\{J\}}|\emptyset}$ is actually very small. Putting everything together, we arrive at the probability
\begin{equation}\label{P_o(M_J)}P_{\emptyset}(M_J)=\frac{\braket{\emptyset|M_J|\emptyset}}{\braket{\emptyset|1_{\{J\}}|\emptyset}}=N_0^{-1} \psi_0(J) \psi_0^{*}(J)\end{equation}
Diagrammatically, this answer is
\begin{equation}\label{eq:HHpovmresult}P_{\emptyset}(M_J)\approx ~~\begin{tikzpicture}[x=0.5pt,y=0.5pt,yscale=-1,xscale=1,baseline={([yshift=0pt]current bounding box.center)}]

\draw  [draw opacity=0][fill={rgb, 255:red, 223; green, 183; blue, 114 }  ,fill opacity=0.7 ] (384.42,56.21) .. controls (382.3,86.41) and (366.32,109.76) .. (347.14,109.45) .. controls (328.41,109.15) and (313.12,86.36) .. (310.96,57.09) -- (347.68,49.67) -- cycle ; \draw  [color={rgb, 255:red, 0; green, 0; blue, 0 }  ,draw opacity=0 ] (384.42,56.21) .. controls (382.3,86.41) and (366.32,109.76) .. (347.14,109.45) .. controls (328.41,109.15) and (313.12,86.36) .. (310.96,57.09) ;  
\draw  [color={rgb, 255:red, 223; green, 183; blue, 114 }  ,draw opacity=0.67 ][fill={rgb, 255:red, 255; green, 255; blue, 255 }  ,fill opacity=1 ] (310.67,56.53) .. controls (310.61,47.82) and (327.08,40.57) .. (347.46,40.33) .. controls (367.83,40.09) and (384.4,46.95) .. (384.45,55.65) .. controls (384.51,64.35) and (368.04,71.6) .. (347.66,71.85) .. controls (327.29,72.09) and (310.72,65.23) .. (310.67,56.53) -- cycle ;
\draw  [draw opacity=0][fill={rgb, 255:red, 223; green, 183; blue, 114 }  ,fill opacity=0.7 ] (310.93,180.73) .. controls (313,150.53) and (328.94,127.14) .. (348.11,127.42) .. controls (366.85,127.69) and (382.17,150.46) .. (384.37,179.73) -- (347.68,187.21) -- cycle ; \draw  [color={rgb, 255:red, 0; green, 0; blue, 0 }  ,draw opacity=0 ] (310.93,180.73) .. controls (313,150.53) and (328.94,127.14) .. (348.11,127.42) .. controls (366.85,127.69) and (382.17,150.46) .. (384.37,179.73) ;  
\draw  [color={rgb, 255:red, 223; green, 183; blue, 114 }  ,draw opacity=0.67 ][fill={rgb, 255:red, 255; green, 255; blue, 255 }  ,fill opacity=1 ] (310.57,180.32) .. controls (310.51,171.62) and (326.98,164.37) .. (347.36,164.12) .. controls (367.73,163.88) and (384.3,170.74) .. (384.35,179.45) .. controls (384.41,188.15) and (367.94,195.4) .. (347.56,195.64) .. controls (327.19,195.89) and (310.62,189.03) .. (310.57,180.32) -- cycle ;
\draw  [color={rgb, 255:red, 223; green, 183; blue, 114 }  ,draw opacity=1 ][fill={rgb, 255:red, 223; green, 183; blue, 114 }  ,fill opacity=0.7 ] (384.73,179.51) .. controls (384.8,188.21) and (368.34,195.5) .. (347.96,195.78) .. controls (327.59,196.06) and (311.01,189.23) .. (310.94,180.53) .. controls (310.87,171.82) and (327.33,164.53) .. (347.71,164.25) .. controls (368.09,163.97) and (384.66,170.8) .. (384.73,179.51) -- cycle ;
\draw  [color={rgb, 255:red, 223; green, 183; blue, 114 }  ,draw opacity=1 ][fill={rgb, 255:red, 223; green, 183; blue, 114 }  ,fill opacity=0.27 ] (384.45,55.51) .. controls (384.52,64.22) and (368.06,71.5) .. (347.69,71.78) .. controls (327.31,72.06) and (310.73,65.24) .. (310.66,56.53) .. controls (310.59,47.82) and (327.06,40.54) .. (347.43,40.26) .. controls (367.81,39.98) and (384.38,46.81) .. (384.45,55.51) -- cycle ;
\draw  [color={rgb, 255:red, 0; green, 0; blue, 0 }  ,draw opacity=0 ][fill={rgb, 255:red, 223; green, 183; blue, 114 }  ,fill opacity=0.7 ] (480.74,114.98) .. controls (480.74,94.21) and (498.26,77.38) .. (519.87,77.38) .. controls (541.49,77.38) and (559.01,94.21) .. (559.01,114.98) .. controls (559.01,135.74) and (541.49,152.57) .. (519.87,152.57) .. controls (498.26,152.57) and (480.74,135.74) .. (480.74,114.98) -- cycle ;
\draw  [color={rgb, 255:red, 208; green, 2; blue, 27 }  ,draw opacity=0.78 ][fill={rgb, 255:red, 223; green, 183; blue, 114 }  ,fill opacity=0 ] (559,113.94) .. controls (559.05,119.57) and (541.57,124.37) .. (519.96,124.66) .. controls (498.34,124.94) and (480.79,120.61) .. (480.74,114.98) .. controls (480.69,109.34) and (498.17,104.54) .. (519.78,104.26) .. controls (541.4,103.97) and (558.95,108.3) .. (559,113.94) -- cycle ;

\draw (343.17,18.46) node [anchor=north west][inner sep=0.75pt]  [font=\small,color={rgb, 255:red, 223; green, 183; blue, 114 }  ,opacity=1 ]  {$J$};
\draw (337.69,200.37) node [anchor=north west][inner sep=0.75pt]  [font=\small,color={rgb, 255:red, 223; green, 183; blue, 114 }  ,opacity=1 ]  {$J$};
\draw (457.66,106.4) node [anchor=north west][inner sep=0.75pt]  [font=\small,color={rgb, 255:red, 208; green, 2; blue, 27 }  ,opacity=0.7 ]  {$K$};
\draw (420,93.4) node [anchor=north west][inner sep=0.75pt]  [font=\Large,color={rgb, 255:red, 208; green, 2; blue, 27 }  ,opacity=0.7 ]  {$\sum\limits_{K}$};
\draw (571.99,92.74) node [anchor=north west][inner sep=0.75pt]  [font=\LARGE]  {$)$};
\draw (579,87.4) node [anchor=north west][inner sep=0.75pt]  [font=\scriptsize]  {$-1$};
\draw (400.99,92.74) node [anchor=north west][inner sep=0.75pt]  [font=\LARGE]  {$($};
\end{tikzpicture}
\end{equation}
The first remark we can make is that this overlap depends on the field configurations, and it is not equal to 1 for all $J$. This means that the no-boundary prescription can still make predictions. Secondly, summing over all $J$ gives a total probability which is exactly 1, as we expect from a probability distribution. Finally, this result agrees with that of Hartle and Hawking. This also implies that fluctuations around the HH saddle, described in the wavefunction of the universe formalism, will yield the same correlations as those predicted from the HH state, which agree with the observed nearly scale-invariant power spectrum.
\subsection{Can the PGM distinguish different states with large overlaps?}
Having addressed the problem of making measurements in the no-boundary state, we move forward with the discussion about whether the PGM allows us to solve the problem of the overlaps being large for naively orthogonal states. As we noted in the introduction, overlaps in BUFT are usually dominated by the disconnected topologies
\begin{equation}\braket{I|J}\approx \psi_0^*(J)\psi_0(I)e^{\Sigma}\end{equation}
implying, at face value, that the universe constantly crunches and re-expands. Because of this process, it seems we can never prepare the state of the universe, as there will always be a large probability of transitioning to a distant state. This not only fails to match our experience as observers but is also a strong departure from canonical quantum gravity, whose non-gravitational limit reduces to standard QFT in curved spacetime.

Multiple solutions to this problem have been suggested in the literature. Some believe that it makes little sense to talk of the quantum mechanics of closed universes without including either an internal observer or a super-observer (as in closed string theory). Subsequently, many proposals have been put forward for the inclusion of an observer\footnote{See also \cite{Kolchmeyer:2024fly, Akers:2025ahe, Cui:2026bcd, Harlow:2026pwe, Chen:2026boh, Freivogel:2026loz} for recent works on including quantum features of the observer and coupling to gravity.} \cite{Anninos:2011af, Chandrasekaran_2023, witten2023algebrasregionsobservers,harlow2026observersalphaparametershartlehawkingstate,zhao2026itbithartlehawkingstate,harlow2025quantummechanicsobserversgravity,Tietto:2025oxn, blommaert2025absoluteentropyobserversnoboundary}, most of which disallow the problematic disconnected topologies.  Others have suggested that BUFT can be cured either by subtracting the no-boundary state from the single-universe states \cite{abdalla2026consistentevaluationnoboundaryproposal} or by restricting the path integral to connected topologies \cite{lehners2026connectedgeometriesgravitationalpath}.

Here, we would like to check whether the peculiar behaviour of overlaps is also shared by probabilities computed using the PGM:
\begin{equation}\label{P_I(M_J)}P_{I}(M_{J})=\frac{\braket{I|M_{J}|I}}{\braket{I|I}}\end{equation}
Let us once again consider only topologies without handles
$$\frac{\braket{I|M_{J}|I}}{\braket{I|I}}=\frac{\braket{I|S^{-1/2}|J}\braket{J|S^{-1/2}|I}}{\braket{I|I}}=\frac{(G^{1/2})_{IJ}(G^{1/2})_{JI}}{G_{II}}$$
\begin{equation}=\frac{\big(C_0(I,J)+D(I,J)((1+N_0)^{1/2}-1)\big)\big(C_0(J,I)+D(J,I)((1+N_0)^{1/2}-1)\big)}{C_0(I,I)+|\psi_0(I)|^2}\end{equation}
where we used equation (\ref{G^nS^n-1}) in the second equality and then (\ref{Gnohandles}) for $G^{1/2}(I,J)$. If we prepared the state $\ket{I}$, we would like to have $P_I(I)\approx 1$ and $\sum \limits_{J\neq I}P_I(J)\approx 0$. With the PGM, the second condition reads
\begin{align}\label{semiclassicscondition}
1-P_I(M_I)
=\sum_{J\ne I}P_I(M_J)
=
\frac{|\psi_0(I)|^2}{1+|\psi_0(I)|^2}
\frac{N_0-|\psi_0(I)|^2}{(1+\sqrt{1+N_0})^2}
\ll 1 .
\end{align}
It is interesting to avoid specifying what $I$ means at this point and to consider the validity of this condition across all possible states in the Hilbert space - including changes of basis. For that, it's useful to write
\begin{equation}
    \psi_0(I)=e_I \sqrt{N_0}
\end{equation}
where $e_I$ is the $I$th component of a unit vector. By writing $\psi_0$ in this way, we immediately satisfy $\sum\limits_J |\psi_0(J)|^2=N_0$. Now let us use our new definition to rewrite the condition (\ref{semiclassicscondition})
\begin{equation}
    \frac{e_I^2 N_0}{1+e_I^2 N_0}\frac{N_0-e_I^2 N_0}{(1+\sqrt{1+N_0})^2}\ll 1
\end{equation}
We wish for this condition to be true for all states. Let's consider some limits. When $N_0\gg 1$, the condition becomes
\begin{equation}
    \frac{e_I^2 N_0}{1+e_I^2 N_0}(1-e_I^2)\ll 1
\end{equation}
This is satisfied for values of $e_I^2$ close to $0$ and $1$, corresponding to considering states that are either close to parallel or close to orthogonal to the HH state. Its maximum value is at $e_I^2\approx N_0^{-1/4}$, where it is violated. This implies that there exists a basis of states for which the probabilities in BUFT have a nice behaviour in this limit: this is the basis $\{\{\ket{\tilde{J}}\},\ket{\emptyset}\}$ where all the $\ket{\tilde{J}}$ states are orthogonal to the no-boundary state. Note, however, that linear combinations of these basis elements might still not satisfy the condition. Let us now go to the limit $N_0\ll 1$, where the condition becomes
\begin{equation}
    N_0^{2}e_I^2(1-e_I^2)\ll 1
\end{equation}
This is satisfied for all values of $e_I^2$. When $N_0$ takes finite intermediate values, the condition has a non-trivial region of $e_I^2$ where it is satisfied. This region gets smaller as $N_0$ becomes larger.

Our interpretation of these results is that a state can only be safely prepared when $N_0\ll 1$. However, this condition - absent complications related to the ultra-local Lorentzian pairing - is equivalent to asking that the cylinder contribution dominate the overlaps $\braket{I|J}$. While this allows us to prepare states, it was not necessary to consider probabilities, as overlaps would already be dominated by the cylinder. This raises the question whether our approach is still valuable in this regime. The answer is yes. The probability we find for the no-boundary state is \eqref{eq:HHpovmresult} no matter the relative magnitudes of the caps and the cylinder. On the other hand, evaluating this probability using the naive projections would give
\begin{align}
    \frac{|\braket{J|\emptyset}|^2}{\braket{J|J}\braket{\emptyset|\emptyset}}\approx \frac{|\psi_0(J)|^2}{C_0(J,J)}\,.
\end{align}
This is still not a normalized probability.

Let us also remark that the condition we have looked at so far called for summing over all possible states $J\neq I$. If, instead, we consider how well the PGM can distinguish between only two states $I$ and $J$ (perhaps smeared in some particular window if we considered them to be continuous), then we find that for $N_0\gg1$, the PGM can distinguish between them well if the following condition is satisfied
\begin{equation}
    \frac{|\psi_0(I)|^2|\psi_0(J)|^2}{N_0}\ll 1
\end{equation}
We find that, even if the overlaps between such states are dominated by the caps, the PGM could be able to distinguish well between them if this non-trivial condition is satisfied.

It would also be interesting to consider situations away from the minisuperspace approximation, where the gauge fixing can have non-trivial effects, potentially making it so the condition (\ref{semiclassicscondition}) is satisfied for large values of the caps.

\subsection{What is the PGM computing?}
What the previous discussion points to - further corroborated by Appendix (\ref{app:PGM}) - is the fact that the PGM provides a better measurement candidate than the normalized naive projections. Nonetheless, it might still be somewhat unclear what it is actually computing for us. To get a better feeling, let us focus on the regime where $N_0$ is very large. Then, as we prove in Appendix (\ref{app:projecting}), the no-boundary state can be approximately fully decomposed in terms of single-universe states
\begin{equation}
    \ket{\emptyset}\approx\sum_J C_J \ket{J}
\end{equation}
We would like to compute the coefficients $C_J$ and see whether they are related to the probabilities computed by the PGM. For that, we act on both sides of this equation with $\bra{J'}S^{-1}$
\begin{equation}
    \braket{J'|S^{-1}|\emptyset}\approx\sum_J C_J \braket{J'|S^{-1}|J}
\end{equation}
However, according to (\ref{JS^{-1}J}), $\braket{J'|S^{-1}|J}=\delta_{J'J}$. And so
\begin{equation}
    C_J\approx\braket{J|S^{-1}|\emptyset}
\end{equation}
If we use (\ref{S^nG^n-1}), this becomes
\begin{equation}
    C_J\approx\sum_K (G^{-1})_{JK}\braket{K|\emptyset}
\end{equation}
After substituting (\ref{eq:gram-inverse-higher-genus}) and doing some algebra, we arrive at
\begin{equation}
    C_J\approx\frac{1}{N_0}\psi_0(J)
\end{equation}
Comparing this result with (\ref{P_o(M_J)}), we realize that  
\begin{equation}P_{\emptyset}(M_J)\approx \frac{|C_J|^2}{\sum\limits_{K}|C_K|^2}\end{equation}
Reassuringly, the PGM is, to leading order, providing us with the properly normalized coefficients of the no-boundary state's decomposition in the $\ket{J}$ basis.
\section{Applications to concrete models}
Before we generalize the above construction to include all possible topology contributions, it is interesting to see how our construction applies in concrete models.  We will start with the toy example of de Sitter JT gravity \cite{MaldacenaTuriaciYang}, and then consider a more realistic four-dimensional inflationary example. In both cases, we do not consider adding higher topologies to the contributions to the GPI. In the JT example, one could try to relax this requirement, using the construction we develop in section \ref{sec:allhandles}. We leave this for future investigation.
\subsection{de Sitter JT gravity}
In this first section, we work with de Sitter JT gravity \cite{Jackiw, Teitelboim}. This is a toy model for a cosmological theory in two dimensions, where the only gravitational degree of freedom is represented by a dilaton. It can be obtained from the reduction of four-dimensional black holes in de Sitter close to the Nariai limit. This theory has been discussed in a variety of works \cite{MaldacenaTuriaciYang,CotlerJensenMaloney2019}, including works on its canonical quantization \cite{held2025hilbertspacesitterjt,AlonsoMonsalveHarlowJefferson2024,NandaSakeTrivedi2023} and a proposed non-perturbative definition \cite{CotlerJensen2024}. Interestingly, the path integral around the HH saddle is one-loop exact in this theory \cite{MaldacenaTuriaciYang,CotlerJensenMaloney2019}. The action of de Sitter JT gravity is
\begin{equation}
 S_{\mathrm{dSJT}}=\frac{\phi_0}{4\pi}\int_{\mathcal M}\!d^2x\sqrt{-g}\,R
 -\frac{\phi_0}{2\pi}\int_{\partial\mathcal M}\!ds\,K +
 \frac{1}{4\pi}\int_{\mathcal M}\!d^2x\sqrt{-g}\,\phi(R-2)
 -\frac{1}{2\pi}\int_{\partial\mathcal M}\!ds\,\phi K,
 \label{eq:dsjt-action}
\end{equation}
where $K$ is the trace of the extrinsic curvature, computed with the outward timelike unit normal, and $\phi_0$ is a constant. Varying $\phi$
sets $R=2$. This motivates treating it as a two-dimensional model for inflation. The first two terms are topological: for a surface $\mathcal M$, they contribute a
weight $e^{S_{\mathrm{top}}\chi(\mathcal M)}$, where $\chi(\mathcal M)$ is the Euler character; a cylinder carries unit
weight, and a disk carries $e^{S_{\mathrm{top}}}$. This parameter can be viewed as half of the de Sitter entropy and controls the topological expansion: adding handles to the contributions we consider in this section would suppress them in powers of $e^{-S_{\rm{top}}}$.

We consider boundary conditions where we fix the value of the dilaton and the reduced boundary length $\ell=a|_\text{boundary}$, so that the physical circumference is $2\pi\ell$ for an FLRW metric $ds^2=-dt^2+a(t)^2 d\varphi^2$. We use the dilaton as a clock (i.e., we compute overlaps of different $\ell$ states at a fixed value of the clock $\phi_b>0$) and select the expanding branch. The remaining quantity $\ell$, which plays the role of the $I,J,\dots$ boundary conditions of the previous sections, represents the analogue of the spatial curvature in four dimensions, which can be thought of as the zero mode for curvature perturbations in an inflationary scenario. We also take both $\ell$ and $\phi_b$ to be large, keeping the ratio $\Phi= \phi_b/2\ell$ fixed. This corresponds to large (and old) universes. Selecting the dilaton as a clock, we can compute the various contributions to the overlap that defines the Gram matrix
$G(\ell,\ell')=\braket{\ell|\ell'}$, and construct the PGM $M_\ell$. Working at the leading order in the topological expansion, i.e., in the no-handle regime of section (\ref{sec:nohandle}), we get two contributions to the Gram matrix: one coming from a short Lorentzian cylinder $C_0(\ell,\ell')$ and one from the HH wavefunction $\psi_0(\ell)$ and its complex conjugate
\begin{align}
    G(\ell,\ell')=\big( C_0(\ell,\ell')+ \psi_0(\ell)\psi^*_0(\ell')\big)e^{\Sigma}\,.
\end{align}
The short cylinder computing the inner product of asymptotic states has been derived from the path integral in \cite{CotlerJensen2024} and by canonical methods in \cite{held2025hilbertspacesitterjt}. The path integral gives
\begin{align}
    C_0(\ell,\ell')=\sqrt{\ell\ell'}\,\delta(\ell-\ell'),
\end{align}
which suggests that our gluing rule can be implemented with the measure $d\ell/\ell$. We choose to rescale each boundary state as $\ket{\ell}=\ket{\ell}_{\mathrm{PI}}/\sqrt\ell$, so that the cylinder becomes
\begin{align}
    C_0(\ell, \ell')=\delta(\ell-\ell'),
\end{align}
and the corresponding gluing measure is the flat measure $d\ell$. This fixes the normalization of the states $\ket{\ell}$ used below. As in section (\ref{sec:nohandle}), our overlaps include the common factor $e^{\Sigma}$ from disconnected bubbles. We define $C_0$ and $\psi_0$ with these bubbles divided out and include their contribution explicitly in the Gram matrix. For the HH contribution, there is only one boundary, so we divide the disk path integral answer by $\sqrt\ell$, obtaining
\begin{equation}
 \psi_0(\ell)=e^{-\Sigma}\braket{\ell|\emptyset}
 =\frac{ e^{S_{\mathrm{top}}}\phi_b^{3/2}}
          {4\sqrt\pi\,\ell^2}
   \exp\left[-i\phi_b\ell+i\frac{\phi_b}{2\ell}\right].
 \label{eq:jt-length-cap}
\end{equation}
We will now compute products of the Gram matrix using the flat measure. The same measure is obtained to leading order from the Klein-Gordon inner product \cite{CotlerJensen2024}. For the asymptotic Wheeler-de Witt wavefunction that corresponds to the HH state $\Psi_{HH}\simeq\psi_0/\sqrt{2\phi_b}$, we have $(\Psi_{HH},\Psi_{HH})_{KG}\simeq\int d\ell\,|\psi_0(\ell)|^2$.

As we can see from the above equation, this model (with the measure we chose) has the feature that the norm of the HH state is divergent. In particular, if we choose a minimal length $\ell_{\rm UV}$, we obtain
\begin{equation}
 \mathcal N_\Lambda
=\int_{\ell_{\mathrm{UV}}}^{\infty}d\ell\,|\psi_0(\ell)|^2
 =\frac{e^{2S_{\mathrm{top}}}\phi_b^3}
        {48\pi\ell_{\mathrm{UV}}^3}.
 \label{eq:jt-length-sphere}
\end{equation}
Notice that the divergence scales with the parameter $\phi_b/\ell$ that we are keeping fixed. We can therefore regulate this contribution by selecting $0<\phi_b/2\ell<\Lambda$, so that the HH norm is now
\begin{equation}
 \mathcal N_\Lambda
 =\frac{e^{2S_{\mathrm{top}}}\Lambda^3}{6\pi}.
 \label{eq:jt-length-sphere2}
\end{equation}
We can now consider probabilities computed using the PGM, and we will see that the unit normalization of the PGM is independent of this choice of cutoff. Let us repeat some steps in this explicit example. First, we compute the n-th power of the (regulated) Gram matrix; the result is the same as in section (\ref{sec:nohandle})
\begin{equation}
 (G_\Lambda^n)(\ell,\ell')=\big(
 \delta(\ell-\ell')+
 \frac{(1+\mathcal N_\Lambda)^n-1}{\mathcal N_\Lambda}\psi_0(\ell)\psi^*_0(\ell')\big)e^{n\Sigma}.
 \label{eq:jt-length-gram-powers}
\end{equation}
Here we use the regulated HH norm. Then it is easy to see that the probability becomes
\begin{equation}
P_\Lambda(M_\ell)
 =\frac{\bra\emptyset M_\ell\ket\emptyset}
        {\braket{\emptyset|1_{\{\ell\}}|\emptyset}}
 =\frac{|\psi_0(\ell)|^2}{\mathcal N_\Lambda}
 =\frac{3\ell_{\mathrm{UV}}^3}{\ell^4},
 \qquad \ell\geq\ell_{\mathrm{UV}}.
 \label{eq:jt-length-probability}
\end{equation}
This ensures that the probabilities sum up to one, independently of the cutoff chosen. However, the probability distribution is still dependent on that cutoff. While this is a feature of this particular model, it is not a generic feature of the POVM construction, and it will be fixed in a situation where the norm of the HH state is finite.

\subsection{Four-dimensional inflationary model}
Now we move on to a more realistic example, using the same setup as in \cite{abdalla2026consistentevaluationnoboundaryproposal}. Some of the calculations we present here are the same as in \cite{abdalla2026consistentevaluationnoboundaryproposal}. We find it useful to repeat some of the steps, referring the reader to the paper for the details. We want to consider a four-dimensional inflationary scenario with the Cauchy slices being spheres. This is the standard situation where the HH state has been discussed. In particular, our Lorentzian action is
\begin{equation}
i S=\frac{1}{16\pi G_N}\int d^4x \sqrt{-g}R-\frac{1}{24\pi G_N}\int d^3 \sigma \sqrt{h}K-\int d^4x \sqrt{-g}\left(\frac{1}{2}(\nabla \phi)^2+V(\phi)\right)
\end{equation}
where $K$ is the trace of the extrinsic curvature. We choose to work with conformal boundary conditions, where we fix $K$, the conformal class of the induced metric, and the value of the inflaton along the boundary.

We make two common approximations. One is the minisuperspace approximation, in which the conformal boundary conditions simplify to $(K,\phi)$, where $K=\frac{3\dot{a}}{a}$. The other is the slow-roll approximation, meaning that we consider a potential which is almost flat near the start of inflation $\phi_{*}$. This time, we fix York time, i.e., $K$, as the clock, and measure changes in the probabilities with respect to $\phi$ at $K=3H$, where $H$ is the observed Hubble constant. The number of e-folds produced by inflation depends on $\phi_*-\phi$.

Working again in the no-handle regime, we get two contributions to the Gram matrix: one from the short cylinder $C_0(\phi,\phi^{'})$ and one from the HH state and its complex conjugate $\psi_0(\phi)=e^{-\Sigma}\braket{\phi|\emptyset}$
\begin{equation}
G(\phi,\phi^{'})=\big(C_0(\phi,\phi^{'})+\psi_0(\phi)\psi^{*}_0(\phi^{'})\big)e^{\Sigma}
\end{equation}
For the cylinder, we use the result obtained in \cite{abdalla2026consistentevaluationnoboundaryproposal}, where it was suggested that
\begin{equation}
    C_0(\phi,\phi^{'})\sim \delta(\phi-\phi^{'})
\end{equation}
While this was not formally proven in the paper, it was implied by an apparent divergence when $\phi=\phi^{'}$. To confirm that the short cylinder is indeed a delta function, one would need to perform the one-loop analysis\footnote{We also expect that it should be easy to prove with group averaging, along the lines of the methods discussed in \cite{Gorbenko:TaddeiVarrone}.}. The other contribution, the HH wavefunction, is
\begin{equation}
    |\psi_0(\phi)|^2\sim e^{\frac{24\pi^2}{V(\phi_*)}}
\end{equation}
After an appropriate normalization of the $\ket{K,\phi}$ basis, the Gram matrix becomes
\begin{equation}
    G(\phi,\phi^{'})=\Big(\delta(\phi-\phi^{'})+\mathcal{F}_{\phi}\mathcal{F}_{\phi^{'}}^*e^{\frac{24\pi^2}{V(\phi_*)}}\Big) e^{\Sigma}
\end{equation}
where $\mathcal{F}$ is a ratio of the one-loop determinants of the cylinder and the HH contributions. As in the JT gravity example, here again, the norm of the HH state depends on features of the potential outside the slow-roll region. For now, we regulate it by putting a cutoff at some value of the inflaton $\mathcal{N}_{\phi_{c}}$. We can now apply our POVM construction to calculate the probability. As before,
\begin{equation}
(G^n_{\phi_c})(\phi,\phi^{'})=\Big(\delta(\phi-\phi^{'})+\frac{(1+\mathcal N_{\phi_{c}})^n-1}{\mathcal N_{\phi_{c}}} \mathcal{F}_{\phi}\mathcal{F}_{\phi^{'}}^* e^{\frac{24\pi^2}{V(\phi_{*})}}\Big) e^{n\Sigma}
\end{equation}
Using this result, one arrives at the probability
\begin{equation}
    P_{\phi_c}(M_\phi)=\frac{\braket{\emptyset|M_\phi|\emptyset}}{\braket{\emptyset|1_{\{\phi\}}|\emptyset}}=\frac{|\psi_0(\phi)|^2}{\mathcal N_{\phi_c}}=\frac{|\mathcal{F}_{\phi}|^2e^{\frac{24\pi^2}{V(\phi_{*})}}}{\mathcal N_{\phi_c}}
\end{equation}
As in the case of JT de Sitter, this clearly sums up to one, independently of the cutoff $\phi_c$.
\section{Including higher-genus contributions}
\label{sec:allhandles}
\subsection{The Gram matrix}
We now consider the full BUFT inner product, i.e. the inner product computed using the gravitational path integral including all higher-genus contributions. Diagrammatically, we denote $\braket{J|I}$ by
$$
$$
The cutting/gluing rule with higher-genus topologies works like so
$$\resizebox{\textwidth}{!}{%
}
$$
It is worth discussing this condition in detail. As we mentioned earlier, unless we are working with a simple topological model, the topological expansion should represent a sum over different possible (complex) manifolds that contribute to the GPI with that topology, including off-shell ones.
Within this context, the higher topologies consist of complex geometries. This was also necessary to demand given that the pair of pants is not a well-defined Lorentzian manifold. As we already discussed in section \ref{sec:nohandle}, this might introduce caveats, which one can avoid by introducing the additional assumption that the cuts can be performed on Lorentzian slices.

Now let us go back to the resolution of the identity on the single-universe subspace. Once again, this is
\begin{equation}
1_{\{J\}}=\sum\limits_{I,J}\ket{I}(G^{-1})_{IJ}\bra{J}
\end{equation}
To calculate the inverse, we will first find an explicit formula for $(G^n)_{IJ}$ and then analytically continue in $n$. The starting point is again
\begin{equation}\label{eq:gram-power-definition-higher-genus}(G^n)_{IJ}=\sum\limits_{K_1,K_2,\dots K_{n-1}} \braket{I|K_1}\braket{K_1|K_2}\dots \braket{K_{n-1}|J}\end{equation}
Induction is one way of solving this. A different, and oftentimes more direct, approach is to consider all possible topologies that contribute to the final result. Then, the coefficient of such a topology is equal to the number of all possible cuts, corresponding to the summed-over intermediate $\{K_i\}_{i=1}^{n-1}$ states, that can be made along it. The topologies that contribute after we perform the sums in (\ref{eq:gram-power-definition-higher-genus}) are the following: all cylinders with handles, all caps with handles possibly multiplied by products of disconnected closed surfaces, and an exponential of the sum over closed surfaces raised to the $n$-th power multiplying every term.

Let us start with the cylinder topologies. There is a unique way to produce the cylinder by making $n-1$ cuts: put all cuts in the bulk of the cylinder (the ordering is fixed by the ordering of the $K$-state inner products). Moving on to the $h=1$ topology, we now have more options. We can distribute the first $m$ cuts above the handle and the remaining $n-m-1$ cuts below, for all $m=0,\dots ,n-1$. Generally, the coefficient of the $h$-handle cylinder topology is equal to the number of ways to make $n-1$ ordered cuts in a cylinder with $h$ handles, which is equivalent to the combinatorics problem of distributing $n-1$ indistinguishable objects into $h+1$ boxes. The answer is, of course, $\binom{h+n-1}{h}$.

Next, we consider the cap terms. A generic such term that contributes to $(G^n)_{IJ}$ is (note that the spheres below represent contributions to the norm of the no-boundary states and not contributions to $\Sigma$)
$$\begin{tikzpicture}[x=0.75pt,y=0.75pt,yscale=-1,xscale=1,baseline={(current bounding box.center)}]

\draw  [draw opacity=0][fill={rgb, 255:red, 223; green, 183; blue, 114 }  ,fill opacity=0.7 ] (285,53.62) .. controls (281.71,106.17) and (255.57,146.91) .. (224.17,146.36) .. controls (193.44,145.82) and (168.42,105.95) .. (165.09,54.91) -- (225.03,42.86) -- cycle ; \draw  [color={rgb, 255:red, 0; green, 0; blue, 0 }  ,draw opacity=0 ] (285,53.62) .. controls (281.71,106.17) and (255.57,146.91) .. (224.17,146.36) .. controls (193.44,145.82) and (168.42,105.95) .. (165.09,54.91) ;  
\draw  [color={rgb, 255:red, 223; green, 183; blue, 114 }  ,draw opacity=0.67 ][fill={rgb, 255:red, 255; green, 255; blue, 255 }  ,fill opacity=1 ] (165.08,54.76) .. controls (164.99,39.69) and (191.55,27.12) .. (224.41,26.7) .. controls (257.26,26.27) and (283.97,38.15) .. (284.06,53.22) .. controls (284.15,68.29) and (257.58,80.86) .. (224.73,81.28) .. controls (191.87,81.7) and (165.17,69.83) .. (165.08,54.76) -- cycle ;
\draw  [color={rgb, 255:red, 223; green, 183; blue, 114 }  ,draw opacity=1 ][fill={rgb, 255:red, 223; green, 183; blue, 114 }  ,fill opacity=0.27 ] (284.66,53.11) .. controls (284.77,68.18) and (258.23,80.79) .. (225.38,81.28) .. controls (192.52,81.77) and (165.8,69.94) .. (165.68,54.87) .. controls (165.57,39.8) and (192.11,27.19) .. (224.97,26.7) .. controls (257.82,26.21) and (284.55,38.04) .. (284.66,53.11) -- cycle ;
\draw  [draw opacity=0][fill={rgb, 255:red, 223; green, 183; blue, 114 }  ,fill opacity=0.7 ] (166.94,245.48) .. controls (169.81,196.46) and (195.24,158.12) .. (226.28,158.07) .. controls (256.61,158.01) and (281.75,194.53) .. (285.77,241.92) -- (226.5,255) -- cycle ; \draw  [color={rgb, 255:red, 0; green, 0; blue, 0 }  ,draw opacity=0 ] (166.94,245.48) .. controls (169.81,196.46) and (195.24,158.12) .. (226.28,158.07) .. controls (256.61,158.01) and (281.75,194.53) .. (285.77,241.92) ;  
\draw  [color={rgb, 255:red, 223; green, 183; blue, 114 }  ,draw opacity=0.67 ][fill={rgb, 255:red, 255; green, 255; blue, 255 }  ,fill opacity=1 ] (166.93,245.53) .. controls (166.71,231.43) and (193.11,219.25) .. (225.9,218.32) .. controls (258.69,217.39) and (285.46,228.07) .. (285.68,242.17) .. controls (285.91,256.28) and (259.51,268.46) .. (226.71,269.39) .. controls (193.92,270.31) and (167.16,259.63) .. (166.93,245.53) -- cycle ;
\draw  [color={rgb, 255:red, 223; green, 183; blue, 114 }  ,draw opacity=1 ][fill={rgb, 255:red, 223; green, 183; blue, 114 }  ,fill opacity=0.7 ] (286.29,242.27) .. controls (286.54,256.37) and (260.15,268.61) .. (227.36,269.6) .. controls (194.57,270.59) and (167.79,259.96) .. (167.54,245.85) .. controls (167.29,231.75) and (193.67,219.51) .. (226.46,218.52) .. controls (259.25,217.53) and (286.04,228.16) .. (286.29,242.27) -- cycle ;
\draw  [color={rgb, 255:red, 0; green, 0; blue, 0 }  ,draw opacity=0 ][fill={rgb, 255:red, 223; green, 183; blue, 114 }  ,fill opacity=0.7 ] (288.08,149.37) .. controls (288.08,120.12) and (312.46,96.4) .. (342.53,96.4) .. controls (372.6,96.4) and (396.98,120.12) .. (396.98,149.37) .. controls (396.98,178.63) and (372.6,202.35) .. (342.53,202.35) .. controls (312.46,202.35) and (288.08,178.63) .. (288.08,149.37) -- cycle ;
\draw  [draw opacity=0] (323.14,148.98) .. controls (321.1,150.34) and (318.88,151.24) .. (316.54,151.56) .. controls (312.12,152.17) and (307.91,150.66) .. (304.35,147.59) -- (314.79,120.43) -- cycle ; \draw   (323.14,148.98) .. controls (321.1,150.34) and (318.88,151.24) .. (316.54,151.56) .. controls (312.12,152.17) and (307.91,150.66) .. (304.35,147.59) ;  
\draw  [draw opacity=0] (299.6,149.87) .. controls (302.39,147.63) and (305.61,146.08) .. (309.12,145.46) .. controls (316.09,144.24) and (322.74,146.94) .. (327.63,152.2) -- (312.2,173.88) -- cycle ; \draw  [color={rgb, 255:red, 0; green, 0; blue, 0 }  ,draw opacity=0 ] (299.6,149.87) .. controls (302.39,147.63) and (305.61,146.08) .. (309.12,145.46) .. controls (316.09,144.24) and (322.74,146.94) .. (327.63,152.2) ;  
\draw [color={rgb, 255:red, 0; green, 0; blue, 0 }  ,draw opacity=0 ][fill={rgb, 255:red, 255; green, 255; blue, 255 }  ,fill opacity=1 ]   (304.35,147.59) .. controls (312,144.33) and (317,144.33) .. (323.14,148.98) .. controls (317,152.6) and (310.2,152.4) .. (304.35,147.59) -- cycle ;
\draw  [draw opacity=0] (382.14,146.98) .. controls (380.1,148.34) and (377.88,149.24) .. (375.54,149.56) .. controls (371.12,150.17) and (366.91,148.66) .. (363.35,145.59) -- (373.79,118.43) -- cycle ; \draw   (382.14,146.98) .. controls (380.1,148.34) and (377.88,149.24) .. (375.54,149.56) .. controls (371.12,150.17) and (366.91,148.66) .. (363.35,145.59) ;  
\draw  [draw opacity=0] (358.6,147.87) .. controls (361.39,145.63) and (364.61,144.08) .. (368.12,143.46) .. controls (375.09,142.24) and (381.74,144.94) .. (386.63,150.2) -- (371.2,171.88) -- cycle ; \draw  [color={rgb, 255:red, 0; green, 0; blue, 0 }  ,draw opacity=0 ] (358.6,147.87) .. controls (361.39,145.63) and (364.61,144.08) .. (368.12,143.46) .. controls (375.09,142.24) and (381.74,144.94) .. (386.63,150.2) ;  
\draw [color={rgb, 255:red, 0; green, 0; blue, 0 }  ,draw opacity=0 ][fill={rgb, 255:red, 255; green, 255; blue, 255 }  ,fill opacity=1 ]   (363.35,145.59) .. controls (371,142.33) and (376,142.33) .. (382.14,146.98) .. controls (376,150.6) and (369.2,150.4) .. (363.35,145.59) -- cycle ;
\draw  [color={rgb, 255:red, 0; green, 0; blue, 0 }  ,draw opacity=0 ][fill={rgb, 255:red, 223; green, 183; blue, 114 }  ,fill opacity=0.7 ] (466.08,150.37) .. controls (466.08,121.12) and (490.46,97.4) .. (520.53,97.4) .. controls (550.6,97.4) and (574.98,121.12) .. (574.98,150.37) .. controls (574.98,179.63) and (550.6,203.35) .. (520.53,203.35) .. controls (490.46,203.35) and (466.08,179.63) .. (466.08,150.37) -- cycle ;
\draw  [draw opacity=0] (502.14,148.98) .. controls (500.1,150.34) and (497.88,151.24) .. (495.54,151.56) .. controls (491.12,152.17) and (486.91,150.66) .. (483.35,147.59) -- (493.79,120.43) -- cycle ; \draw   (502.14,148.98) .. controls (500.1,150.34) and (497.88,151.24) .. (495.54,151.56) .. controls (491.12,152.17) and (486.91,150.66) .. (483.35,147.59) ;  
\draw  [draw opacity=0] (478.6,149.87) .. controls (481.39,147.63) and (484.61,146.08) .. (488.12,145.46) .. controls (495.09,144.24) and (501.74,146.94) .. (506.63,152.2) -- (491.2,173.88) -- cycle ; \draw  [color={rgb, 255:red, 0; green, 0; blue, 0 }  ,draw opacity=0 ] (478.6,149.87) .. controls (481.39,147.63) and (484.61,146.08) .. (488.12,145.46) .. controls (495.09,144.24) and (501.74,146.94) .. (506.63,152.2) ;  
\draw [color={rgb, 255:red, 0; green, 0; blue, 0 }  ,draw opacity=0 ][fill={rgb, 255:red, 255; green, 255; blue, 255 }  ,fill opacity=1 ]   (483.35,147.59) .. controls (491,144.33) and (496,144.33) .. (502.14,148.98) .. controls (496,152.6) and (489.2,152.4) .. (483.35,147.59) -- cycle ;
\draw  [draw opacity=0] (561.14,146.98) .. controls (559.1,148.34) and (556.88,149.24) .. (554.54,149.56) .. controls (550.12,150.17) and (545.91,148.66) .. (542.35,145.59) -- (552.79,118.43) -- cycle ; \draw   (561.14,146.98) .. controls (559.1,148.34) and (556.88,149.24) .. (554.54,149.56) .. controls (550.12,150.17) and (545.91,148.66) .. (542.35,145.59) ;  
\draw  [draw opacity=0] (537.6,147.87) .. controls (540.39,145.63) and (543.61,144.08) .. (547.12,143.46) .. controls (554.09,142.24) and (560.74,144.94) .. (565.63,150.2) -- (550.2,171.88) -- cycle ; \draw  [color={rgb, 255:red, 0; green, 0; blue, 0 }  ,draw opacity=0 ] (537.6,147.87) .. controls (540.39,145.63) and (543.61,144.08) .. (547.12,143.46) .. controls (554.09,142.24) and (560.74,144.94) .. (565.63,150.2) ;  
\draw [color={rgb, 255:red, 0; green, 0; blue, 0 }  ,draw opacity=0 ][fill={rgb, 255:red, 255; green, 255; blue, 255 }  ,fill opacity=1 ]   (542.35,145.59) .. controls (550,142.33) and (555,142.33) .. (561.14,146.98) .. controls (555,150.6) and (548.2,150.4) .. (542.35,145.59) -- cycle ;
\draw  [draw opacity=0] (212.14,95.98) .. controls (210.1,97.34) and (207.88,98.24) .. (205.54,98.56) .. controls (201.12,99.17) and (196.91,97.66) .. (193.35,94.59) -- (203.79,67.43) -- cycle ; \draw   (212.14,95.98) .. controls (210.1,97.34) and (207.88,98.24) .. (205.54,98.56) .. controls (201.12,99.17) and (196.91,97.66) .. (193.35,94.59) ;  
\draw  [draw opacity=0] (188.6,96.87) .. controls (191.39,94.63) and (194.61,93.08) .. (198.12,92.46) .. controls (205.09,91.24) and (211.74,93.94) .. (216.63,99.2) -- (201.2,120.88) -- cycle ; \draw  [color={rgb, 255:red, 0; green, 0; blue, 0 }  ,draw opacity=0 ] (188.6,96.87) .. controls (191.39,94.63) and (194.61,93.08) .. (198.12,92.46) .. controls (205.09,91.24) and (211.74,93.94) .. (216.63,99.2) ;  
\draw [color={rgb, 255:red, 0; green, 0; blue, 0 }  ,draw opacity=0 ][fill={rgb, 255:red, 255; green, 255; blue, 255 }  ,fill opacity=1 ]   (193.35,94.59) .. controls (201,91.33) and (206,91.33) .. (212.14,95.98) .. controls (206,99.6) and (199.2,99.4) .. (193.35,94.59) -- cycle ;
\draw  [draw opacity=0] (262.14,94.98) .. controls (260.1,96.34) and (257.88,97.24) .. (255.54,97.56) .. controls (251.12,98.17) and (246.91,96.66) .. (243.35,93.59) -- (253.79,66.43) -- cycle ; \draw   (262.14,94.98) .. controls (260.1,96.34) and (257.88,97.24) .. (255.54,97.56) .. controls (251.12,98.17) and (246.91,96.66) .. (243.35,93.59) ;  
\draw  [draw opacity=0] (238.6,95.87) .. controls (241.39,93.63) and (244.61,92.08) .. (248.12,91.46) .. controls (255.09,90.24) and (261.74,92.94) .. (266.63,98.2) -- (251.2,119.88) -- cycle ; \draw  [color={rgb, 255:red, 0; green, 0; blue, 0 }  ,draw opacity=0 ] (238.6,95.87) .. controls (241.39,93.63) and (244.61,92.08) .. (248.12,91.46) .. controls (255.09,90.24) and (261.74,92.94) .. (266.63,98.2) ;  
\draw [color={rgb, 255:red, 0; green, 0; blue, 0 }  ,draw opacity=0 ][fill={rgb, 255:red, 255; green, 255; blue, 255 }  ,fill opacity=1 ]   (243.35,93.59) .. controls (251,90.33) and (256,90.33) .. (262.14,94.98) .. controls (256,98.6) and (249.2,98.4) .. (243.35,93.59) -- cycle ;
\draw  [draw opacity=0] (211.14,209.98) .. controls (209.1,211.34) and (206.88,212.24) .. (204.54,212.56) .. controls (200.12,213.17) and (195.91,211.66) .. (192.35,208.59) -- (202.79,181.43) -- cycle ; \draw   (211.14,209.98) .. controls (209.1,211.34) and (206.88,212.24) .. (204.54,212.56) .. controls (200.12,213.17) and (195.91,211.66) .. (192.35,208.59) ;  
\draw  [draw opacity=0] (187.6,210.87) .. controls (190.39,208.63) and (193.61,207.08) .. (197.12,206.46) .. controls (204.09,205.24) and (210.74,207.94) .. (215.63,213.2) -- (200.2,234.88) -- cycle ; \draw  [color={rgb, 255:red, 0; green, 0; blue, 0 }  ,draw opacity=0 ] (187.6,210.87) .. controls (190.39,208.63) and (193.61,207.08) .. (197.12,206.46) .. controls (204.09,205.24) and (210.74,207.94) .. (215.63,213.2) ;  
\draw [color={rgb, 255:red, 0; green, 0; blue, 0 }  ,draw opacity=0 ][fill={rgb, 255:red, 255; green, 255; blue, 255 }  ,fill opacity=1 ]   (192.35,208.59) .. controls (200,205.33) and (205,205.33) .. (211.14,209.98) .. controls (205,213.6) and (198.2,213.4) .. (192.35,208.59) -- cycle ;
\draw  [draw opacity=0] (262.14,208.98) .. controls (260.1,210.34) and (257.88,211.24) .. (255.54,211.56) .. controls (251.12,212.17) and (246.91,210.66) .. (243.35,207.59) -- (253.79,180.43) -- cycle ; \draw   (262.14,208.98) .. controls (260.1,210.34) and (257.88,211.24) .. (255.54,211.56) .. controls (251.12,212.17) and (246.91,210.66) .. (243.35,207.59) ;  
\draw  [draw opacity=0] (238.6,209.87) .. controls (241.39,207.63) and (244.61,206.08) .. (248.12,205.46) .. controls (255.09,204.24) and (261.74,206.94) .. (266.63,212.2) -- (251.2,233.88) -- cycle ; \draw  [color={rgb, 255:red, 0; green, 0; blue, 0 }  ,draw opacity=0 ] (238.6,209.87) .. controls (241.39,207.63) and (244.61,206.08) .. (248.12,205.46) .. controls (255.09,204.24) and (261.74,206.94) .. (266.63,212.2) ;  
\draw [color={rgb, 255:red, 0; green, 0; blue, 0 }  ,draw opacity=0 ][fill={rgb, 255:red, 255; green, 255; blue, 255 }  ,fill opacity=1 ]   (243.35,207.59) .. controls (251,204.33) and (256,204.33) .. (262.14,208.98) .. controls (256,212.6) and (249.2,212.4) .. (243.35,207.59) -- cycle ;

\draw (218.09,279.18) node [anchor=north west][inner sep=0.75pt]  [font=\Large,color={rgb, 255:red, 223; green, 183; blue, 114 }  ,opacity=1 ,rotate=-358.81]  {$J$};
\draw (218.07,92.75) node [anchor=north west][inner sep=0.75pt]  [font=\footnotesize]  {$\dotsc $};
\draw (221.81,107.75) node [anchor=north west][inner sep=0.75pt]  [font=\normalfont]  {$h_{J}$};
\draw (219.2,107.35) node [anchor=north west][inner sep=0.75pt]  [font=\small,rotate=-270]  {$\{$};
\draw (218.07,205.75) node [anchor=north west][inner sep=0.75pt]  [font=\footnotesize]  {$\dotsc $};
\draw (220.69,181.75) node [anchor=north west][inner sep=0.75pt]  [font=\normalfont]  {$h_{I}$};
\draw (234.67,196.35) node [anchor=north west][inner sep=0.75pt]  [font=\small,rotate=-90]  {$\{$};
\draw (419.28,144.36) node [anchor=north west][inner sep=0.75pt]  [font=\footnotesize]  {$\dotsc $};
\draw (334.19,144.15) node [anchor=north west][inner sep=0.75pt]  [font=\footnotesize]  {$\dotsc $};
\draw (337.11,119.34) node [anchor=north west][inner sep=0.75pt]  [font=\normalfont]  {$h_{1}$};
\draw (350.79,133.75) node [anchor=north west][inner sep=0.75pt]  [font=\small,rotate=-90]  {$\{$};
\draw (420.6,121.18) node [anchor=north west][inner sep=0.75pt]  [font=\normalfont]  {$M$};
\draw (435.77,135.6) node [anchor=north west][inner sep=0.75pt]  [font=\small,rotate=-90]  {$\{$};
\draw (514.19,144.15) node [anchor=north west][inner sep=0.75pt]  [font=\footnotesize]  {$\dotsc $};
\draw (514.11,117.34) node [anchor=north west][inner sep=0.75pt]  [font=\normalfont]  {$h_{M}$};
\draw (530.79,133.75) node [anchor=north west][inner sep=0.75pt]  [font=\normalfont,rotate=-90]  {$\{$};
\draw (218.09,0.36) node [anchor=north west][inner sep=0.75pt]  [font=\Large,color={rgb, 255:red, 223; green, 183; blue, 114 }  ,opacity=1 ,rotate=-358.81]  {$I$};

\end{tikzpicture}$$
which includes two caps, with $h_I$ handles on the cap attached to the $I$-state and $h_J$ handles on the cap attached to the $J$-state, and $M$ spheres with $h_1$ handles on the first sphere, $h_2$ handles on the second, and so on. Since we are computing the n-th power of the Gram matrix, we have $n-1$ states available to distribute. This is analogous to a problem which asks for the number of ways we can distribute $n-1$ objects among $\sum\limits_{k=1}^Mh_k+h_I+h_J+M+2$ boxes such that $M$ disjoint collections of these boxes (with the $m$-th collection containing $h_m$ boxes) are required to have at least one object in them. What we described is a standard inclusion-exclusion problem in combinatorics, and the answer turns out to be
\begin{equation}\sum_{X\subset \{1,\dots,M\}}(-1)^{|X|}\binom{h_{\text{tot}}-\sum\limits_{m\in X}h_m+M+n-|X|}{h_{\text{tot}}-\sum\limits_{m\in X}h_m+M-|X|+1}\end{equation}
where $h_{\text{tot}}=\sum\limits_{k=1}^Mh_k+h_I+h_J$.

For convenience, let us denote the cap with $h$ handles attached to the boundary condition $I$ by $\psi_h(I)$, the norm of two caps with $h$ handles in total by $N_h$\footnote{To remain consistent with our gluing rules, we assume here that $\sum\limits_{K}\psi_{h_1}(K)\psi^*_{h_2}(K)=N_{h_1+h_2}$ for any $h_1,h_2$.}, and the cylinder with upper boundary condition $J$, lower boundary condition $I$, and $h$ handles by $C_h(I,J)$. Compactly, we can write the analytic continuation of the $n$-th power of the Gram matrix as
\begin{multline}\label{G}
(G^n)_{IJ}=e^{n\Sigma}\Biggl(\sum_{h=0}^{\infty}\frac{\Gamma(h+n)}{\Gamma(h+1)\Gamma(n)}C_h(I,J)\\
+\sum_{M\geq 0}\sum_{\substack{h_I,h_J\\h_1,h_2,\dots,h_M}}\sum_{X\subset \{1,\dots,M\}}(-1)^{|X|}\frac{\Gamma(h_{\text{tot}}-\sum\limits_{m\in X}h_m+M+n-|X|+1)}{\Gamma(h_{\text{tot}}-\sum\limits_{m\in X}h_m+M-|X|+2)\Gamma(n)}\\
{}\times\psi_{h_J}^{*}(J)\psi_{h_I}(I)N_{h_1}\dots N_{h_M}\Biggr)
\end{multline}
Once again, we have naively analytically continued in $n$. As an important check, we verify in Appendix (\ref{app:resid}) that the inverse of the Gram matrix implied by (\ref{G})
\begin{equation}\label{eq:gram-inverse-higher-genus}(G^{-1})_{IJ}=e^{-\Sigma}\Big(C_0(I,J)-C_1(I,J)+\sum_{M=0}^{\infty}\sum_{h_1,\dots h_M}(-1)^{M+1}\psi_0^{*}(J)\psi_0(I)N_{h_1}\dots N_{h_M}\Big)\end{equation}
reproduces the identity.

\subsection{Measuring with the PGM and the small-norm expansion}
Let us go back to the quantity
\begin{equation}\label{eq:pgm-probability-higher-genus}P_{\emptyset}(M_J)=\frac{\braket{\emptyset|M_J|\emptyset}}{\braket{\emptyset|1_{\{J\}}|\emptyset}}=\frac{\braket{\emptyset|S^{-1/2}|J}\braket{J|S^{-1/2}|\emptyset}}{\braket{\emptyset|1_{\{J\}}|\emptyset}}\end{equation}
where we now consider the full genus expansion, as above. After we insert (\ref{S^nfullyconnected}) into (\ref{eq:pgm-probability-higher-genus}), the numerator only requires that we compute $G^{-3/2}$. Using (\ref{G}), we find, for $n=-3/2$,
\begin{multline}
(G^{-3/2})_{IJ}=\Big(C_0(I,J)-\frac{3}{2}C_1(I,J)-\frac{3}{2}\psi_0^{*}(J)\psi_0(I)\\
+\frac{3}{8}\psi_0^{*}(J)\psi_1(I)+\frac{3}{8}\psi_1^{*}(J)\psi_0(I)+\frac{15}{8}\psi_0^{*}(J)\psi_0(I)N_0\\
+\frac{25}{16}\psi_0^{*}(J)\psi_0(I)N_1-\frac{5}{16}\psi_1^{*}(J)\psi_0(I)N_0-\frac{5}{16}\psi_0^{*}(J)\psi_1(I)N_0+\dots\Big)\\
{}\times\mathrm{exp}(-3/2 \Sigma)
\end{multline}
For the denominator, we first insert (\ref{eq:gram-inverse-higher-genus}) into the identity
\begin{multline}
\braket{\emptyset|1_{\{J\}}|\emptyset}=\sum_{I,J}\sum_{h_I,h_J}\psi^{*}_{h_{I}}(I)\\
{}\times\Bigl(C_0(I,J)-C_1(I,J)+\psi_0(I)\psi^{*}_0(J)\sum_{M\geq 0}(-1)^{M+1}\big(\sum_h N_h\big)^M\Bigr)\\
\times\psi_{h_{J}}(J)e^{\Sigma}
\end{multline}
Then, as we explain in Appendix (\ref{app:resid}), the role of $C_1$ in $G^{-1}$ is to cancel the topological overcounting produced by $C_0$ multiplying all terms from the left and the right, while the cap term in $G^{-1}$ produces two more $\sum\limits_hS_h$ terms
\begin{equation}
    \braket{\emptyset|1_{\{J\}}|\emptyset}=\Big(\sum_h N_h+\sum_{M\geq 0}(-1)^{M+1}\big(\sum_h N_h\big)^{M+2}\Big)e^{\Sigma}=\sum_{M\geq1}(-1)^{M+1}\big(\sum_h N_h\big)^Me^{\Sigma}
\end{equation}
If we assume $\sum\limits_h N_h\ll 1$, this becomes
\begin{equation}
    \braket{\emptyset|1_{\{J\}}|\emptyset}=\frac{\sum\limits_{h}N_h}{1+\sum\limits_{h^{'}}N_{h^{'}}}e^{\Sigma}
\end{equation}
Notice that the discrepancy we find between $\braket{\emptyset|\emptyset}$ and $\braket{\emptyset|1_{\{J\}}|\emptyset}$, in this limit, is very large. With these results, the probability becomes
\begin{equation}P_{\emptyset}(M_J)=\frac{\psi_0(J)\psi_0^*(J)+\frac{1}{2}\psi_1(J)\psi^*_0(J)+\frac{1}{2}\psi_0(J)\psi_1^*(J)+\dots}{\frac{\sum\limits_{h}N_h}{1+\sum\limits_{h^{'}}N_{h^{'}}}}\end{equation}
To leading order, then, we have
\begin{equation}P_{\emptyset}(M_J)\approx ~~\begin{tikzpicture}[x=0.5pt,y=0.5pt,yscale=-1,xscale=1,baseline={([yshift=0pt]current bounding box.center)}]

\draw  [draw opacity=0][fill={rgb, 255:red, 223; green, 183; blue, 114 }  ,fill opacity=0.7 ] (384.42,56.21) .. controls (382.3,86.41) and (366.32,109.76) .. (347.14,109.45) .. controls (328.41,109.15) and (313.12,86.36) .. (310.96,57.09) -- (347.68,49.67) -- cycle ; \draw  [color={rgb, 255:red, 0; green, 0; blue, 0 }  ,draw opacity=0 ] (384.42,56.21) .. controls (382.3,86.41) and (366.32,109.76) .. (347.14,109.45) .. controls (328.41,109.15) and (313.12,86.36) .. (310.96,57.09) ;  
\draw  [color={rgb, 255:red, 223; green, 183; blue, 114 }  ,draw opacity=0.67 ][fill={rgb, 255:red, 255; green, 255; blue, 255 }  ,fill opacity=1 ] (310.67,56.53) .. controls (310.61,47.82) and (327.08,40.57) .. (347.46,40.33) .. controls (367.83,40.09) and (384.4,46.95) .. (384.45,55.65) .. controls (384.51,64.35) and (368.04,71.6) .. (347.66,71.85) .. controls (327.29,72.09) and (310.72,65.23) .. (310.67,56.53) -- cycle ;
\draw  [draw opacity=0][fill={rgb, 255:red, 223; green, 183; blue, 114 }  ,fill opacity=0.7 ] (310.93,180.73) .. controls (313,150.53) and (328.94,127.14) .. (348.11,127.42) .. controls (366.85,127.69) and (382.17,150.46) .. (384.37,179.73) -- (347.68,187.21) -- cycle ; \draw  [color={rgb, 255:red, 0; green, 0; blue, 0 }  ,draw opacity=0 ] (310.93,180.73) .. controls (313,150.53) and (328.94,127.14) .. (348.11,127.42) .. controls (366.85,127.69) and (382.17,150.46) .. (384.37,179.73) ;  
\draw  [color={rgb, 255:red, 223; green, 183; blue, 114 }  ,draw opacity=0.67 ][fill={rgb, 255:red, 255; green, 255; blue, 255 }  ,fill opacity=1 ] (310.57,180.32) .. controls (310.51,171.62) and (326.98,164.37) .. (347.36,164.12) .. controls (367.73,163.88) and (384.3,170.74) .. (384.35,179.45) .. controls (384.41,188.15) and (367.94,195.4) .. (347.56,195.64) .. controls (327.19,195.89) and (310.62,189.03) .. (310.57,180.32) -- cycle ;
\draw  [color={rgb, 255:red, 223; green, 183; blue, 114 }  ,draw opacity=1 ][fill={rgb, 255:red, 223; green, 183; blue, 114 }  ,fill opacity=0.7 ] (384.73,179.51) .. controls (384.8,188.21) and (368.34,195.5) .. (347.96,195.78) .. controls (327.59,196.06) and (311.01,189.23) .. (310.94,180.53) .. controls (310.87,171.82) and (327.33,164.53) .. (347.71,164.25) .. controls (368.09,163.97) and (384.66,170.8) .. (384.73,179.51) -- cycle ;
\draw  [color={rgb, 255:red, 223; green, 183; blue, 114 }  ,draw opacity=1 ][fill={rgb, 255:red, 223; green, 183; blue, 114 }  ,fill opacity=0.27 ] (384.45,55.51) .. controls (384.52,64.22) and (368.06,71.5) .. (347.69,71.78) .. controls (327.31,72.06) and (310.73,65.24) .. (310.66,56.53) .. controls (310.59,47.82) and (327.06,40.54) .. (347.43,40.26) .. controls (367.81,39.98) and (384.38,46.81) .. (384.45,55.51) -- cycle ;
\draw  [color={rgb, 255:red, 0; green, 0; blue, 0 }  ,draw opacity=0 ][fill={rgb, 255:red, 223; green, 183; blue, 114 }  ,fill opacity=0.7 ] (480.74,114.98) .. controls (480.74,94.21) and (498.26,77.38) .. (519.87,77.38) .. controls (541.49,77.38) and (559.01,94.21) .. (559.01,114.98) .. controls (559.01,135.74) and (541.49,152.57) .. (519.87,152.57) .. controls (498.26,152.57) and (480.74,135.74) .. (480.74,114.98) -- cycle ;
\draw  [color={rgb, 255:red, 208; green, 2; blue, 27 }  ,draw opacity=0.78 ][fill={rgb, 255:red, 223; green, 183; blue, 114 }  ,fill opacity=0 ] (559,113.94) .. controls (559.05,119.57) and (541.57,124.37) .. (519.96,124.66) .. controls (498.34,124.94) and (480.79,120.61) .. (480.74,114.98) .. controls (480.69,109.34) and (498.17,104.54) .. (519.78,104.26) .. controls (541.4,103.97) and (558.95,108.3) .. (559,113.94) -- cycle ;

\draw (343.17,18.46) node [anchor=north west][inner sep=0.75pt]  [font=\small,color={rgb, 255:red, 223; green, 183; blue, 114 }  ,opacity=1 ]  {$J$};
\draw (337.69,200.37) node [anchor=north west][inner sep=0.75pt]  [font=\small,color={rgb, 255:red, 223; green, 183; blue, 114 }  ,opacity=1 ]  {$J$};
\draw (457.66,106.4) node [anchor=north west][inner sep=0.75pt]  [font=\small,color={rgb, 255:red, 208; green, 2; blue, 27 }  ,opacity=0.7 ]  {$K$};
\draw (420,93.4) node [anchor=north west][inner sep=0.75pt]  [font=\Large,color={rgb, 255:red, 208; green, 2; blue, 27 }  ,opacity=0.7 ]  {$\sum\limits_{K}$};
\draw (571.99,92.74) node [anchor=north west][inner sep=0.75pt]  [font=\LARGE]  {$)$};
\draw (579,87.4) node [anchor=north west][inner sep=0.75pt]  [font=\scriptsize]  {$-1$};
\draw (400.99,92.74) node [anchor=north west][inner sep=0.75pt]  [font=\LARGE]  {$($};
\end{tikzpicture}
\end{equation}
 Once again, the leading-order contribution agrees with the properly normalized result of Hartle and Hawking. Note that in this regime, where the norm of the HH state is small, the cap contributions themselves are also small\footnote{We do not expect any caveats related to the ultra-local Lorentzian pairing giving zero norm even if the caps are large, since the clock is used to gauge fix it.}. Even in this case, using the normalization in \cite{abdalla2026consistentevaluationnoboundaryproposal} would give an unnormalized probability distribution with individual probabilities that are different from the ones we found, no matter what the finite value of the caps is. Therefore, the POVM is necessary even in the case when the states are almost orthogonal.

\section{Statistical approach}
In the statistical approach to the gravitational path integral, as the name suggests, we adopt a humbler statistical physics approach. Some motivation for this is that, within the GPI, we can rarely compute more than a few saddle points and possibly some one-loop corrections around them. Additionally, there exist quantities whose changes we cannot detect perturbatively. Hence, it is reasonable to treat the GPI as a machine that implements a statistical rather than a fundamental averaging procedure. In practice, this means that instead of claiming that the GPI computes the inner product $\braket{I|J}$ in the fundamental theory, we claim to be computing the coarse-grained inner product
\begin{equation}\overline{\braket{I|J}}=\int d\mu \braket{I|J}(\mu)\end{equation}
which is defined through some type of averaging over the quantities $\mu$ within a single fundamental theory where $\braket{I|J}$ is computed \cite{Cotler_2017,saad2019jtgravitymatrixintegral,Langhoff_2020,chandra2022coarsegrainingpurestates,de_Boer_2024,liu2026rampplateauwormholesaveraging}. For our purposes, it is enough to postulate the existence of some averaging procedure without specifying it further. Apart from the conceptual differences between the two approaches, there is also a major practical difference when we compute products of multiple inner products. Whereas in BUFT these can be treated separately, in the statistical approach we are always averaging over the whole quantity, i.e.
\begin{equation}\overline{\braket{I|J}\braket{K|L}}=\int d\mu \braket{I|J}(\mu)\braket{K|L}(\mu)\end{equation}
which is computed by summing over all possible wormholes between all states under the average. In other words, the following is true
\begin{equation}\braket{I|J}\braket{K|L}\neq \braket{I,K|J,L}=\overline{\braket{I|J}\braket{K|L}}\end{equation}
where the rightmost inner product is computed in the statistical approach and the other two in BUFT.
\subsection{Are all probabilities 1?}
The quantity we are interested in computing is
\begin{equation}\frac{\overline{|\bra{\emptyset } S^{-1/2}\ket{J} |^{2}}}{\overline{\braket{\emptyset |1_{\{J\}}|\emptyset }}}\end{equation}
We have the freedom to make the following manipulations in the numerator
\begin{equation}\overline{|\bra{\emptyset } S^{-1/2}\ket{J} |^{2}}=\overline{\braket{\emptyset|\emptyset}\braket{J|S^{-1}|J}}=\overline{\braket{\emptyset|\emptyset}(G^{0})_{JJ}}=\overline{(G^0)_{JJ}}\end{equation}
where we simply rearranged the states and then used equation (\ref{G^nS^n-1}) in the second equality. Similarly, for the denominator,
\begin{multline}
\overline{\braket{\emptyset|1_{\{J\}}|\emptyset}}=\overline{\sum_{I,J}\braket{\emptyset|I}(G^{-1})_{IJ}\braket{J|\emptyset}}\\
=\overline{\braket{\emptyset|\emptyset}\sum_{I,J}\braket{J|I}(G^{-1})_{IJ}}=\overline{\braket{\emptyset|\emptyset}\sum_{J}(G^0)_{JJ}}=\rm{span}(\{J\})
\end{multline}
where $\rm{span}(\{J\})$ is the span of the basis $\{\ket{J}\}$. Now, it's important to consider the fact that the basis $\{\ket{J}\}$ is overcomplete. This means that the zeroth power of the Gram matrix is really the product of the Gram matrix with its pseudoinverse, $G^0=GG^{+}$. The pseudoinverse is defined in Appendix \ref{app:PGM}. So, we find that
\begin{equation}
    P_{\emptyset}(M_J)=0\rm{~~or~~}\frac{1}{\rm{span}(\{J\})}
\end{equation}
In particular, among those $J$'s that point in the same direction, only one will have non-zero probability. The result reflects the one-dimensional fundamental Hilbert space while ensuring that the sum of all probabilities is $1$.

\section{Discussion}
In this paper, we revisited how to define measurement probabilities in quantum cosmology when the gravitational path integral includes a sum over spacetime topologies. We considered two interpretations: baby universe field theory (BUFT), in which the path integral computes inner products between quantum states of closed universes determined by boundary conditions on Cauchy surfaces, and the statistical approach, in which it computes averages of such inner products and their products.
Our main point is that some of the puzzling features recently found for the no-boundary state can be traced to the prescription used to normalize probabilities. In particular, the dominance of disconnected contributions in overlaps is not by itself evidence that the no-boundary proposal has lost its predictive power. 

Our key observation is that the BUFT basis of states labelled by boundary metric and field configurations is non-orthogonal. Consequently, measurements in this Hilbert space should be carried out by positive operator-valued measures POVMs. We constructed a simple POVM, the pretty good measurement (PGM), and showed that it leads to a well-defined probability interpretation. For the no-boundary state, the resulting probability agrees, to leading order in a topological expansion, with the original Hartle-Hawking prescription. When we applied the PGM to generic states, we found that there is a large probability of observing a state which is different from the one we prepared. Within our treatment, the only way to avoid it is to work in the regime where BUFT reduces to canonical gravity. In this regime, the problem does not show up even in the overlaps, since the cylinder contribution dominates them. However, our construction still yields a normalized probability in the no-boundary state, whereas a projective measurement does not.
Another solution to the above-mentioned issues uses observers to motivate additional rules for the gravitational path integral that remove disconnected topologies. It would be interesting to investigate the relation between that proposal and ours. Indeed, our construction assumes the existence of a clock field, which in some situations is somewhat analogous to an observer \cite{Chen:2024rpx, Speranza:2025joj}.

We also constructed our POVM at all orders in the bulk topological expansion, without relying on a specific model, but assuming that such an expansion exists. We then checked this construction at the lowest topological order in two models: de Sitter Jackiw-Teitelboim gravity and four-dimensional slow-roll inflation. In the former model, we expect that it may be possible to check our proposal at all orders in the topological expansion, building on the work of \cite{CotlerJensen2024}. As a bridge between this two-dimensional case and a realistic test in four dimensions, one might consider three-dimensional gravity, where gravitational corrections and topologies are under better control \cite{Collier:2025lux,Chandra:2026awz}.

We further showed that the probabilities in the statistical approach, as measured by the PGM, are consistent with a one-dimensional fundamental Hilbert space. Unfortunately, this implies that there is no way to produce non-trivial quantum mechanics from the statistical approach unless an observer is introduced.

Several interesting questions remain open. Our proposal makes measurements dependent on the choice of POVM. It would therefore be crucial to investigate whether other natural POVMs exist in BUFT and whether they give different probabilities in a cosmological setting. A related question is whether there is a sense in which natural cosmological evolution, for example reheating, implemented the PGM or a related POVM. This is a crucial observational point that we do not yet have an answer to.

Perhaps a natural POVM could be identified by relating our $\ket{J}$ states and the POVM to the $\alpha$-states, which provide an orthogonal basis of the Hilbert space of BUFT.
However, relating our POVM to $\alpha$-states requires addressing another open question: the inclusion of multi-component universes in the construction. Physically, the restriction to a single universe can be motivated by noting that we observe (a few patches of) one single component of the universe. This reasoning, however, calls for tracing over the other components, whereas we implemented a projection. For POVMs evaluated in the no-boundary state, we showed in Appendix \ref{app:projecting} that these multi-universe components are subleading when the norm of the HH state is large, but the multi-component contributions may be important in the generic case, or in computing the POVM in other states. We expect that our construction can be generalized to this broader case, but this requires addressing subtleties associated with the different geometries connecting universes in the overlaps. 

Finally, our POVM recovers the Hartle-Hawking probability distribution, whose prediction for the gravitational zero modes contradicts observations. New saddles of the gravitational path integral have been introduced in an attempt to resolve this issue. In particular, the so-called bra-ket wormholes \cite{ChenGorbenkoMaldacena2020, fumagalli2025sitterbraketwormholes, Blommaert:2025rgw, Godet:2026gqw, blommaert2026cosmologicalnecklaceproblem} are formulated in terms of the density matrix for the universe and semiclassically produce a mixed state. It is therefore natural to ask how to include them in our POVM construction. This generalization of our construction is of great interest and deserves further study.

\acknowledgments
We acknowledge fruitful discussions with Ahmed Abdalla, Vijay Balasubramanian, Jacqueline Caminiti, Alice De Vito, Filip Her\v{c}ek, Mykhaylo Usatyuk, Mattia Varrone, Jan de Boer, and Alex Westphal. BF and MP were partially supported by the Heising-Simons Foundation ‘Observational Signatures
of Quantum Gravity’ QuRIOS collaboration grant.

\appendix
\section{Pretty good measurements in Quantum Mechanics}\label{app:PGM}
To get a feeling for the pretty good measurement, let us provide a simple example in Quantum Mechanics. Consider an obviously overcomplete set of states
\begin{equation}
    \ket{0},    \ket{1},    \ket{+}=\frac{\ket{0}+\ket{1}}{\sqrt{2}}
\end{equation}
and say, for example, that our system happens to be in the state $\ket{\psi}=\ket{0}$. We could try to perform measurements using the naive projections 
\begin{equation}
P_{\psi}(i)=\frac{\braket{\psi|i}\braket{i|\psi}}{\braket{i|i}\braket{\psi|\psi}}
\end{equation}
But we would find that the probabilities do not add up to one
\begin{equation}
    P_{\psi}(0)=1,~~P_{\psi}(1)=0,~~P_{\psi}(+)=\frac{1}{2}
\end{equation}
Perhaps one might want to insist on using these projections by normalizing the probabilities 
\begin{equation}
    P_{\psi}(0)\approx0.67,~~P_{\psi}(1)=0,~~P_{\psi}(+)\approx 0.33
\end{equation}
Let us then compare this result with the one obtained by using the pretty good measurement. We can calculate the Gram matrix
\begin{equation}
G=
\begin{pmatrix}
1 & 0 & \dfrac{1}{\sqrt{2}} \\[6pt]
0 & 1 & \dfrac{1}{\sqrt{2}} \\[6pt]
\dfrac{1}{\sqrt{2}} & \dfrac{1}{\sqrt{2}} & 1
\end{pmatrix}
\end{equation}
Its conventional inverse is not well-defined, since $G$ is a rank-2 matrix, reflecting the fact that the basis is overcomplete. However, we can define its pseudo-inverse (also called the Moore-Penrose inverse). If $G$ has an eigenvalue decomposition 
\begin{equation}
    G=P\Lambda P^{-1}
\end{equation}
then its pseudoinverse, sometimes denoted $G^{+}$, is
\begin{equation}
    G^{+}=P\Lambda^{+}P^{-1}
\end{equation}
where $\Lambda^{+}$ is the pseudoinverse of a diagonal matrix, defined by inverting all non-zero eigenvalues while keeping zeros fixed. It can be easily checked that our Gram matrix has the pseudoinverse
\begin{equation}
   G^{+}=
\begin{pmatrix}
\frac{5}{8} & -\frac{3}{8} & \frac{\sqrt{2}}{8} \\[6pt]
-\frac{3}{8} & \frac{5}{8} & \frac{\sqrt{2}}{8} \\[6pt]
\frac{\sqrt{2}}{8} & \frac{\sqrt{2}}{8} & \frac{1}{4}
\end{pmatrix} 
\end{equation}
Using this, one can indeed show that
\begin{equation}
    1=\sum_{i,j}\ket{i}(G^{+})_{ij}\bra{j}
\end{equation}
Now, the PGM is made up of the following operators
\begin{equation}
    M_0=S^{-1/2}\ket{0}\bra{0}S^{-1/2},~ M_1=S^{-1/2}\ket{1}\bra{1}S^{-1/2},~ M_+=S^{-1/2}\ket{+}\bra{+}S^{-1/2}
\end{equation}
In this basis,
\begin{equation}
    S=
    \begin{pmatrix}
\frac{3}{2} & \frac{1}{2}  \\[6pt]
\frac{1}{2} & \frac{3}{2} 
\end{pmatrix}
\end{equation}
One can calculate $S^{-1/2}$ either directly or by relating it to $G^{-3/2}$. Both methods give
\begin{equation}
    S^{-1/2}=
    \begin{pmatrix}
\frac{1}{2}+\frac{\sqrt{2}}{4} & -\frac{1}{2}+\frac{\sqrt{2}}{4}  \\[6pt]
-\frac{1}{2}+\frac{\sqrt{2}}{4} & \frac{1}{2}+\frac{\sqrt{2}}{4} 
\end{pmatrix}
\end{equation}
Finally, the probabilities constructed by the PGM, defined as $P_{\psi}(M_i)=\frac{\braket{\psi|M_i|\psi}}{\braket{\psi|\psi}}$, are
\begin{equation}
    P_{0}(M_0)\approx 0.73, ~~P_0(M_1)\approx 0.02,~~ P_0(M_+)\approx 0.25
\end{equation}
We see that, as opposed to the naive ones, these probabilities add up to one. Secondly, even after we normalize the naive projections, the probabilities constructed by the PGM give a better success rate in distinguishing the state $\ket{0}$. While in this case using the naive projections may not introduce such a disastrous error, it is expected that the more non-orthogonal the basis is, the more necessary the PGM becomes. This should be manifest in the example we investigate in the main body of the paper.
\section{Oddities of non-orthogonal bases}\label{app:oddities}
Let us play around for a bit with the counterintuitive properties of non-orthogonal bases. Imagine we are given a Hilbert space together with an orthonormal basis spanned by $\ket{a}$ as well as a non-orthogonal (possibly overcomplete) basis spanned by $\ket{j}$, related by $\ket{j}=\sum\limits_{a}B_{j,a}\ket{a}$. 

The matrix elements of an operator $Q$ in these bases are by definition $Q_{ab}=\bra{a}Q\ket{b}$ and $Q_{ij}=\bra{i}Q\ket{j}$. What about $Q^2$? In the orthonormal basis, we are allowed to use the unremarkable identity $(Q^2)_{ab}=\sum\limits_cQ_{ac}Q_{cb}$. However, in the non-orthogonal basis, this no longer holds
\begin{equation}(Q^2)_{ij}=\bra{i}Q^2\ket{j}\neq \sum_{k}Q_{ik}Q_{kj}=\sum_{k}\bra{i}Q\ket{k}\bra{k}Q\ket{j}=\bra{i}QSQ\ket{j}=(QSQ)_{ij}\end{equation}
where $S=\sum\limits_{k}\ket{k}\bra{k}$. For example, this implies the following funny relation 
\begin{equation}\sum_{k}S_{ik}S_{kj}=(S^3)_{ij}\end{equation}
So, the map between matrix representations and operators in the non-orthogonal basis is
\begin{equation}[X]*[Y]\leftrightarrow XSY\end{equation}
and we always have to be careful which one we actually need. 

In this work, we have mostly treated $S^n$ as an operator, so the above remarks make little difference. However, we have repeatedly assumed $G^n$ represents multiplication of the individual Gram matrices. Here is why this is a reasonable assumption. Firstly, note that the entries
\begin{equation}G_{ij}=\braket{i|j}\end{equation}
can be viewed as the matrix elements of the identity operator. From this point of view,
\begin{equation}\label{naive G^n}
    (G^n)_{ij}\stackrel{?}{=}G_{ij}
\end{equation}
If we instead assume that by $(G^n)_{ij}$ we mean
\begin{equation}(G^n)_{ij}=\sum_{k_1,\dots,k_{n-1}}G_{ik_1}G_{k_1k_2}\dots G_{k_{n-1}j}\end{equation}
then by the map
\begin{equation}[1]*[1]*\dots*[1]\leftrightarrow 1S1S\dots S1\end{equation}
we find that 
\begin{equation}\label{G^nS^n-1} (G^n)_{ij}=(S^{n-1})_{ij}
\end{equation}
The corresponding operator relation is
\begin{equation}\label{S^nG^n-1}
S^n=\sum_{k_1,k_2}\ket{k_1}(G^{n-1})_{k_1k_2}\bra{k_2}
\end{equation}
That this is more reasonable than (\ref{naive G^n}) should be clear. In fact, for $n=0$ we get
\begin{equation}1_{\{j\}}=\sum_{i,j}\ket{i}(G^{-1})_{ij}\bra{j}\end{equation}
To make things clearer, let us project this analysis onto the orthonormal basis. For that, we first need the following two identities
\begin{equation}G_{ij}=(B^{\dagger}B)_{ij}\end{equation}
\begin{equation}S_{ab}=(BB^{\dagger})_{ab}\end{equation}
which immediately imply
\begin{equation}(S^n)_{ab}=((BB^{\dagger})(BB^{\dagger})\dots (BB^{\dagger}))_{ab}=(B(B^{\dagger}B)(B^{\dagger}B)\dots (B^{\dagger}B)B^{\dagger})_{ab}=(BG^{n-1}B^{\dagger})_{ab}\end{equation}

\section{Projecting onto the single-universe Hilbert space}\label{app:projecting}
\textbf{Projecting the no-boundary state}: Let us restate some basic facts about BUFT. Generic states in the full BUFT Hilbert space are multi-universe states $\ket{J_1,J_2,\dots,J_N}$, where $J_1,J_2,\dots,J_N$ are boundary conditions imposed on disconnected codimension-one surfaces. States with different numbers of boundaries have non-zero overlap, as is manifest in the cap contributions to their overlap. As for the no-boundary state, we expect that it has a decomposition
\begin{equation}\label{vacdecomp}\ket{\emptyset}=\sum_{N\geq1}\sum_{J_{1},\dots,J_{N}}C_{J_1,\dots,J_N} \ket{J_1,\dots,J_N}\end{equation}
For cosmological purposes, we would like to restrict our attention to the subspace spanned by single-universe states. The projection of the vacuum onto that subspace should be $1_{\{J\}}\ket{\emptyset}$. A useful check is to verify that the overlaps of any single-universe state $\ket{J}$ with $1_{\{J\}}\ket{\emptyset}$ and $\ket{\emptyset}$ are equal. As usual, we focus on the no-handle regime. Then, the latter is
\begin{equation}
    \braket{J|\emptyset}=\psi_0(J)e^{\Sigma}
\end{equation}
For the former, we first compute the projection of the no-boundary state
$$1_{\{J\}}\ket{\emptyset}=\sum_{I,J}\ket{I}(G^{-1})_{IJ}\braket{J|\emptyset}=\sum_{I,J}\ket{I}\big(D_{IJ}-\frac{1}{1+N_0}\psi_0(I)\psi_0^{*}(J)\big)\psi_0(J)=$$
\begin{equation}\label{1_J|O>}\frac{1}{1+N_0}\sum_{I}\psi_0(I)\ket{I}\end{equation}
and so
$$\braket{J|1_{\{J\}}|\emptyset}=\frac{1}{1+N_0}\sum_{K}\psi_0(K)\big(\delta_{JK}+\psi_0(J)\psi_0^{*}(K)\big)e^{\Sigma}=\psi_0(J)e^{\Sigma}$$
We conclude that $\braket{J|\emptyset}=\braket{J|1_{\{J\}}|\emptyset}$.

Despite that, $\ket{\emptyset}$ and $1_{\{J\}}\ket{\emptyset}$ are different states, since, as we have already shown in the main body of the paper, there is a small discrepancy between $\braket{\emptyset|\emptyset}=e^{\Sigma}$ and $\braket{\emptyset|1_{\{J\}}|\emptyset}=\frac{N_0}{1+N_0}e^{\Sigma}$. What corroborates (\ref{vacdecomp}), and in particular the need for multi-universe states, is the fact that the aforementioned small discrepancy is identical to the one between \[
\begin{aligned}
\braket{J_1,J_2|J_3,J_4}&\supset \psi_0(J_1)\psi_0(J_2)\psi^{*}_0(J_3)\psi^{*}_0(J_4)\\
\text{and}\quad\braket{J_1,J_2|1_{\{J\}}|J_3,J_4}&\supset \frac{N_0}{1+N_0}\psi_0(J_1)\psi_0(J_2)\psi^{*}_0(J_3)\psi^{*}_0(J_4).
\end{aligned}
\] \vspace{0.2in}\\
\textbf{Orthogonalization procedure}: With that in mind, it is interesting to connect our orthogonalization procedure with that of \cite{abdalla2026consistentevaluationnoboundaryproposal}. While we did not explicitly orthogonalize the basis $\{\ket{J}\}$, the PGM we used essentially did this through $\ket{\hat{J}}\coloneqq S^{-1/2}\ket{J}$. This corresponds to the Löwdin orthogonalization procedure \cite{Lowdin:1955zzb}. First, let us see what this evaluates to (up to exponential factors)
\begin{equation}\label{S^-1/2|J>}
    S^{-1/2}\ket{J}=\sum_{K}(G^{-1/2})_{KJ}\ket{K}=\ket{J}-\frac{1}{N_0}\psi^{*}_0(J)\sum_K \psi_0(K)\big((1+N_0)^{-1/2}-1\big)\ket{K}
\end{equation}
It is easy to show that these states are orthogonal
\begin{equation}\braket{\hat{I}|\hat{J}}=\bra{I}S^{-1/2}S^{-1/2}\ket{J}=\braket{I|S^{-1}|J}=(G^0)_{IJ}=\delta_{IJ}\end{equation}
In \cite{abdalla2026consistentevaluationnoboundaryproposal}, on the other hand, the authors suggested the following redefinition for the basis states
\begin{equation}\label{BerkeleyJ}\ket{\tilde{J}}\coloneqq \ket{J}-\psi^{*}_0(J) \ket{\emptyset}\end{equation}
The redefined states indeed satisfy $\braket{\tilde{I}|\tilde{J}}=\delta_{\tilde{I},\tilde{J}}$, but they also satisfy $\braket{\emptyset|\tilde{J}}=0$. The latter condition is of course not satisfied by our basis $\ket{\hat{J}}$. Clearly, the two orthogonalization procedures are inequivalent, as we also remarked in the main body of the paper. As stated in equation (\ref{vacdecomp}), the vacuum decomposes in terms of the whole tower of multi-universe states. So when it is subtracted out in (\ref{BerkeleyJ}), the subspace spanned by $\{\ket{\tilde{J}}\}$ is mixed with the subspace spanned by the multi-universe states, achieving orthogonality with the no-boundary state. In contrast, when we orthogonalize, we make explicit use of the single-universe states alone through $S^{-1/2}$, allowing our new basis $\{\ket{\hat{J}}\}$ to span the same subspace as $\{\ket{J}\}$. In fact, it is known that out of all orthogonalization procedures, Löwdin orthogonalization alters basis states the least in a least-squares sense \cite{1975JChPh..62.2745A}.

Something interesting happens when $N_0$ diverges. The first peculiar property of this limit is that
$$\braket{\emptyset|\emptyset}=\braket{\emptyset|1_{\{J\}}|\emptyset}$$
implying that the no-boundary state sits inside the single-universe subspace. Even weirder is the fact that (\ref{S^-1/2|J>}) and (\ref{1_J|O>}) seem to suggest that in this limit
$$\ket{\tilde{J}}\stackrel{?}{=}\ket{\hat{J}}$$
i.e. that our orthogonalization procedure agrees with that of \cite{abdalla2026consistentevaluationnoboundaryproposal}. However, we encounter a paradox, wherein we have to claim both that there is no overlap of the no-boundary state with $\ket{\hat{J}}$ and that the no-boundary state lives entirely inside the subspace spanned by $\ket{\hat{J}}$. The resolution comes from a careful treatment of the order of limits. For example, notice that
\begin{equation}\frac{|\braket{\hat{J}|\emptyset}|^2}{\braket{\emptyset|\emptyset}}=\frac{\psi_0(J)\psi_0^*(J)}{N_0}\end{equation}
And so, even in the $N_0\rightarrow \infty$ limit, we should have
\begin{equation}
    \sum_J \frac{|\braket{\hat{J}|\emptyset}|^2}{\braket{\emptyset|\emptyset}}=\sum_J \frac{\psi_0(J)\psi_0^*(J)}{N_0}=1
\end{equation}
The paradox is an artefact of us trying to normalize a non-normalizable state. Importantly, it still holds that the likelihood of different single-universe states being produced by the no-boundary state is expressed through the coefficient of $N_0^{-1}$. In other words, while in this case the PGM does not produce normalized probabilities, it does provide us with the correct probability distribution!

To illuminate the situation, consider a simple example of an $N$-dimensional vector space, together with the vectors $v_n=(0,\dots,f(n),\dots,0)$, where the only non-zero entry is the $n$-th one, and the vector $V=(1,1,\dots,1)$. Then, in the $N\rightarrow \infty$ limit, the vectors $v_n$ and $V$ still have non-zero overlap, but the probability
\begin{equation}P_{V}(v_n)=\frac{(v_n,V)^2}{(V,V)}=\frac{f(n)^2}{N}\end{equation}
seems to be zero. The reason is that probabilities with $V$ are formally non-normalizable. However, the most likely vectors $v_n$ are still determined by the coefficient of the $1/N$ factor in $P_V(v_n)$.

\section{Resolution of the identity}\label{app:resid}
In this appendix, we will show explicitly that 
\begin{equation}\label{resofid}
    \braket{K|L}=\sum_{I,J}\braket{K|I}(G^{-1})_{IJ}\braket{J|L}
\end{equation}
First, we need to compute $(G^{-1})_{IJ}$. For that, we plug $n=-1$ into (\ref{G}). Naively, it may seem that all terms are zero, since both denominators contain $\Gamma(-1)$. Our only rescue can be a similar divergence from the numerators. For example, the only cylinder terms that can contribute are those with $h=0,1$. Given that $\Gamma(-1)/\Gamma(-1)=1$ and $\Gamma(0)/\Gamma(-1)=-1$, their coefficients are indeed $1$ and $-1$, respectively. For the cap terms, we again need to require that the numerator is divergent, i.e. that $h_{\text{tot}}-\sum\limits_{m\in X}h_m+M-|X|\leq 0$. But the restrictions $M\geq |X|$ and $h_{\text{tot}}\geq\sum\limits_{m\in X}h_m$ also need to be satisfied. Equality in the former holds when all spheres are excluded in the inclusion-exclusion sum, i.e., when $X=\{1,\dots,M\}$, whereas equality in the latter holds when $h_I=h_J=0$. Putting everything together, we find that
\begin{equation}\label{eq:gram-inverse-appendix}(G^{-1})_{IJ}=e^{-\Sigma}\Big(C_0(I,J)-C_1(I,J)+\sum_{M=0}^{\infty}\sum_{h_1,\dots h_M}(-1)^{M+1}\psi_0^{*}(J)\psi_0(I)N_{h_1}\dots N_{h_M}\Big)\end{equation}
Now, we go back to (\ref{resofid}). The left-hand side, by assumption, is
\begin{equation}\braket{K|L}=\Big[\sum_{h} C_h(K,L)+\sum_{h_1,h_2}\psi_{h_1}(K)\psi^{*}_{h_2}(L)\Big]e^{\Sigma}\end{equation}
Let us expand the right-hand side, using (\ref{eq:gram-inverse-appendix})
\begin{multline}\label{G-1proof}
\sum_{I,J}\braket{K|I}(G^{-1})_{IJ}\braket{J|L}=\sum_{I,J}\Bigl[\sum_hC_h(K,I)+\sum_{h_1,h_2}\psi_{h_1}(K)\psi^{*}_{h_2}(I)\Bigr]\\
{}\times\Bigl[C_0(I,J)-C_1(I,J)+\sum_{M}(-1)^{M+1}\sum_{h_1,\dots,h_M}N_{h_1}\dots N_{h_M}\psi_0^{*}(J)\psi_0(I)\Bigr]\\
{}\times\Bigl[\sum_{h^{'}}C_{h^{'}}(J,L)+\sum_{h_1^{'},h_2^{'}}\psi_{h_1^{'}}(J)\psi^{*}_{h_2^{*}}(L)\Bigr]e^{\Sigma}
\end{multline}
The terms with $h$ handles that are produced by the cylinder $C_0(I,J)$ of $(G^{-1})_{IJ}$ multiplying from the left and right are overcounted by $h+1$, since this is the number of ways to produce an $h$-handle topology by concatenation of two other topologies with handles. On the other hand, the terms with $h$ handles that are produced by $C_1(I,J)$ of $(G^{-1})_{IJ}$ are overcounted by $h$, since this is the number of ways to produce an $(h-1)$-handle topology by concatenation of other topologies with handles. The last handle is of course provided by $C_1(I,J)$ itself. The additional negative sign in front of $C_1(I,J)$ exactly cancels the overcounting produced by $C_0(I,J)$. So, the contributions from $C_0(I,J)-C_1(I,J)$ multiplying all terms from the left and right are
\begin{equation}\sum_h C_h(K,L)+\sum_{h_1,h_2}2\psi_{h_1}(K)\psi^{*}_{h_2}(L)+\sum_{h_1,h_2,h_3}\psi_{h_1}(K)\psi_{h_2}^{*}(L)N_{h_3}\end{equation}
The contributions from
\[
\sum\limits_{M}(-1)^{M+1}\sum\limits_{h_1,\dots,h_M}N_{h_1}\dots N_{h_M}\psi_0^{*}(J)\psi_0(I)
\]
multiplying all terms from the left and right are
$$\sum_{M}\sum_{h_1,\dots,h_M}(-1)^{M+1}N_{h_1}\dots N_{h_M}\Big[\sum_{h^{'}_1,h^{'}_2 }\psi_{h^{'}_1}(K)\psi^{*}_{h^{'}_2}(L)+2\sum_{h^{'}_1,h^{'}_2 ,h^{'}_3}\psi_{h^{'}_1}(K)\psi^{*}_{h^{'}_2}(L)N_{h^{'}_3}$$
\begin{equation}\label{S^N}+\sum_{h^{'}_1,h^{'}_2 ,h^{'}_3,h^{'}_4}\psi_{h^{'}_1}(K)\psi^{*}_{h^{'}_2}(L)N_{h^{'}_3}N_{h^{'}_4}\Big]\end{equation}
We will now hide the sums over $h$ to reduce clutter, but will assume that each term implicitly contains a sum over its handles. Returning to (\ref{G-1proof}) and expanding the sum over $M$ from (\ref{S^N}), we get
$$\sum_{I,J}\braket{K|I}(G^{-1})_{IJ}\braket{J|L}=\Big[C(K,L)+2\psi(K)\psi^{*}(L)+\psi(K)\psi^{*}(L)N$$
$$-\psi(K)\psi^{*}(L)-2\psi(K)\psi^{*}(L)N-\psi(K)\psi^{*}(L)N^2$$
$$+\psi(K)\psi^{*}(L)N+2\psi(K)\psi^{*}(L)N^2+\psi(K)\psi^{*}(L)N^3$$
$$-\psi(K)\psi^{*}(L)N^2-2\psi(K)\psi^{*}(L)N^3-\psi(K)\psi^{*}(L)N^4$$
$$+\psi(K)\psi^{*}(L)N^3+2\psi(K)\psi^{*}(L)N^4+\psi(K)\psi^{*}(L)N^5$$
\begin{equation}+\dots\Big]e^{\Sigma}\end{equation}
Notice that all $\psi(K)\psi^{*}(L)N^M$ terms with $M>0$ cancel along the counter-diagonal, leaving a single term $\psi(K)\psi^{*}(L)$. This concludes the proof that
\begin{equation}\sum_{I,J}\braket{K|I}(G^{-1})_{IJ}\braket{J|L}=\Big[\sum_{h}C_h(K,L)+\sum_{h_1,h_2}\psi_{h_1}(K)\psi^{*}_{h_2}(L)\Big]e^{\Sigma}=\braket{K|L}\end{equation}



\bibliographystyle{JHEP}
\bibliography{biblio}
\end{document}